\documentclass[twocolumn]{svjour3}
\smartqed
\usepackage{amsmath}
\usepackage{amssymb}
\usepackage{amsfonts}
\usepackage{graphicx}
\usepackage{enumerate}
\usepackage[colorlinks=true,linkcolor=blue,citecolor=blue,urlcolor=blue]{hyperref}
\journalname{Eur. Phys. J. C}

\newcommand{\be}{\begin{equation}}
\newcommand{\en}{\end{equation}}
\newcommand{\bea}{\begin{eqnarray}}
\newcommand{\ena}{\end{eqnarray}}
\begin{document}
\title{The embedding function in the construction of traversable wormholes with one or several throats}
\author{Mauricio Cataldo}
\institute{Mauricio Cataldo \at
Departamento de F\'isica, Facultad de Ciencias,
Universidad del B\'io-B\'io, Avenida Collao 1202, Casilla 5-C,
Concepci\'on, Chile \\
\email{mcataldo@ubiobio.cl}
}
\date{Received: date / Accepted: date}
\maketitle

\begin{abstract}
We develop a method to construct static, spherically symmetric traversable wormholes in which the generating function is the embedding function $z(r)$, or its inverse $r(z)$, instead of the shape function $b(r)$. The embedding in Euclidean space is then guaranteed, and a geometry with several throats is described by a single function $r(z)$. The ratio $z''/z'^3$ at the throat determines whether the throat is nondegenerate, degenerate or singular, and whether the matter is finite there. The energy density can be nonnegative everywhere only if the embedding surface nowhere lies below the Flamm paraboloid with the same throat radius, and a pointwise condition on $r(z)$ determines whether the wormhole is supported by phantom matter in the whole space. Rescaling $z$ makes the energy density positive at any nondegenerate throat. The integral of $\rho+p_r$ over the equatorial surface weighted with $e^{-\phi}$, $\int(\rho+p_r)\,e^{-\phi}\,dA$, depends only on the asymptotic values of $\phi$, whatever the number of throats. The method is applied to three families. The first one contains the wormhole of Rueda et al., for which we obtain the density and the pressures in closed form. The second one consists of wormholes with two and three symmetric throats, which can have positive energy density at all their throats and, for $\phi=0$, satisfy all the pointwise energy conditions around the anti-throats. The third one, given by power-law profiles, includes wormholes with positive energy density in the whole space, although the null energy condition is still violated.
\end{abstract}

\section{Introduction}\label{sec:intro}

Traversable wormholes are usually constructed by prescribing part of the geometry and obtaining the matter content from the Einstein equations. In the approach of Morris and Thorne~\cite{Morris 1,Morris 2,Visser}, the geometry is given by a redshift function $\phi(r)$ and a shape function $b(r)$. The shape function can be prescribed directly~\cite{Bahamonde2016,LoboOliveira2009,Rahaman,Mishra,Ghosh,Samanta,Cataldo:2017ard,Cataldo:2017yec}, or obtained from a given energy density, as in Ref.~\cite{Kuhfittig}, where it follows from the dark matter profile of a galactic halo. Wormholes that are not asymptotically flat have also been studied~\cite{Garattini,Tello,Jusufi}. The function $b(r)$ determines the geometry, but it does not show it directly. The embedding surface must be obtained afterwards by integration, and it does not exist where $b(r)<0$. In addition, $b(r)$ is defined in terms of the areal radius, which is not a good coordinate at the throat, and more than one function $b(r)$ is needed if the geometry has several throats. Most of this literature deals with wormholes with a single throat. Geometries with two or more throats have received much less attention. They appear in general relativity with chiral fields~\cite{Charalampidis2013} or with phantom scalar fields coupled to nonlinear electrodynamics~\cite{Crispim2025}, in Einstein--scalar--Gauss--Bonnet gravity~\cite{Antoniou2020}, and in the recent constructions discussed below.

The embedding diagram is usually drawn after the solution has been found. Here we reverse the procedure and take the embedding surface as the starting point. The generating function is then the embedding function $z(r)$, or its inverse $r(z)$, which we call the profile of the wormhole.

Particular solutions have been generated in this way. Rueda et al.~\cite{Rueda} proposed a logarithmic embedding function, and the geodesics and the accretion onto the resulting wormhole were studied in Ref.~\cite{Rueda A}. The two-throat wormhole of Ref.~\cite{TwoThroats} was obtained by prescribing $r(z)$. Wormholes with an arbitrary number of throats were constructed in Ref.~\cite{LoboN} by prescribing the derivative of the areal radius with respect to the proper radial distance. Other two-throat solutions are given in Refs.~\cite{Pradhan2026,Amaral2026}, and solutions with up to four throats in Ref.~\cite{Cunha2026}. To our knowledge, a general method that determines which properties of the wormhole follow from the embedding function, before the solution is computed, has not been developed.

In this paper we develop such a method. The Morris--Thorne constraints are translated into conditions on $z(r)$, and criteria that hold for any embedding function are derived. These criteria give the type of throat and the finiteness of the matter there, the sign of the energy density by comparison with the Flamm paraboloid, the condition for a wormhole supported by phantom matter in the whole space, and the value of an integral that measures the violation of the null energy condition, for any regular redshift function and any number of throats. We also show that, in terms of the profile $r(z)$, the metric and the Einstein equations are regular at the throats, and that a single function describes geometries with any number of throats, so that the method applies to them without changes.

Since every shape function determines an embedding function in the regions where $b\geq0$, which always contain the throats, the published solutions can also be analyzed in this way. Instead of reanalyzing them, we apply the method to three families chosen to illustrate different aspects of it. The first one contains the wormhole of Ref.~\cite{Rueda}, and the criteria explain why the square root of the logarithm gives a nondegenerate throat with finite matter. The second one consists of wormholes with two and three symmetric throats, which show the advantage of a single profile $r(z)$. The third one is given by power-law profiles, which can be analyzed completely and include wormholes with positive energy density in the whole space.

The paper is organized as follows. Section~\ref{SectionII} presents the method and the general criteria. Sections~\ref{SectionIII}, \ref{SectionTT} and~\ref{SectionPL} contain the three applications, and Sec.~\ref{SectionV} presents our conclusions. Derivations are given in the appendices.

\section{The approach to construct traversable wormholes}\label{SectionII}
We consider static, spherically symmetric spacetimes with the Morris--Thorne metric~\cite{Morris 1,Morris 2}
\begin{equation}
ds^2 = -e^{2\phi(r)} dt^2 + \frac{dr^2}{1 - \frac{b(r)}{r}} + r^2(d\theta^2 + \sin^2\theta \, d\varphi^2), \label{MMT}
\end{equation}
where $\phi(r)$ is the redshift function, $b(r)$ is the shape function and $r$ is the areal radius, so that spheres of constant $r$ have area $4\pi r^2$. We use the signature $(-,+,+,+)$, units with $c=1$, and $\kappa=8\pi G$. This metric describes a traversable wormhole if the following constraints are satisfied~\cite{Morris 1,Morris 2,Visser}.
\begin{enumerate}[(i)]
\item There are no horizons, so that $e^{\phi(r)}$ is finite and nonzero everywhere.
\item There is a throat, a sphere of minimum radius $r_0$ at which
\begin{equation}
b(r_0) = r_0. \label{br0}
\end{equation}
\item The surface opens outward at the throat (flare-out condition),
\begin{equation}
\frac{d^2r}{dz^2} > 0, \label{rdez}
\end{equation}
where $z(r)$ is the embedding function, defined by
\begin{equation}
\frac{dz}{dr} = \pm \left(\frac{b(r)}{r - b(r)}\right)^{1/2}. \label{z(r)}
\end{equation}
The two signs correspond to the two sides of the throat. An equivalent form is
\begin{equation}
\frac{b(r) - rb'(r)}{2b^2(r)} > 0. \label{flareout}
\end{equation}
\item The proper radial distance
\begin{equation}
l(r) = \pm \int_{r_0}^{r} \frac{dr'}{\sqrt{1 - \frac{b(r')}{r'}}} \label{rd}
\end{equation}
is real, which requires, for all $r\geq r_0$,
\begin{equation}
\frac{b(r)}{r} \leq 1, \label{cc}
\end{equation}
with the equality only at the throat.
\item If the wormhole is asymptotically flat,
\begin{equation}
\frac{b(r)}{r} \to 0 \quad \text{as } r\to\infty. \label{Asflat}
\end{equation}
\end{enumerate}
The derivation of the relationship~(\ref{z(r)}) follows from an isometric embedding procedure wherein we embed the spacelike hypersurface characterized by $t = \text{constant}$ and $\theta = \pi/2$ of the Morris-Thorne metric~(\ref{MMT}) into three-dimensional Euclidean space. The resulting two-dimensional metric slice assumes the form
\begin{eqnarray*}
ds_s^2 = \frac{dr^2}{1 -\frac{b(r)}{r}}+ r^2 d\varphi^2. \,\,\,\,\, \label{corteMMT}
\end{eqnarray*}
The Euclidean space will be expressed in cylindrical coordinates $(r,\varphi,z)$
\begin{eqnarray*}
ds^2 =dr^2+ r^2 d\varphi^2+dz^2. \,\,\,\,\, \label{Euclides}
\end{eqnarray*}
The comparison between both metrics indicates that
\begin{eqnarray*}
\frac{dr^2}{1 -\frac{b(r)}{r}}=dr^2+dz^2=\left(1+\left(\frac{dz}{dr}\right)^2  \right) dr^2,
\end{eqnarray*}
which yields Eq.~(\ref{z(r)}) in the form
\begin{eqnarray}
\left(\frac{dz}{dr}\right)^2=\frac{b(r)}{r-b(r)}. \label{z(r)2}
\end{eqnarray}
Using this result, we can express the metric function $b(r)$ as
\begin{eqnarray} b \! \left(r \right) = \frac{r \left(\frac{dz}{d r}\right)^{2}}{1+\left(\frac{dz}{d r} \right)^{2}}. \label{byz}
\end{eqnarray}
Substituting this expression into metric~(\ref{MMT}), we obtain
\begin{eqnarray}
ds^2 = -e^{2 \phi(r)} dt^2 + \left( 1+\left(\frac{dz(r)}{d r}\right)^{2} \right) dr^2 + \nonumber \\ r^2 (d\theta^2 + \sin^2 \theta d\varphi^2). \,\,\,\,\, \label{MMTZ} 
\end{eqnarray}

Since $z(r)$ is real, $g_{rr}=1+z'^2\geq1$, which is equivalent to $b\geq0$. Metric~(\ref{MMTZ}) is therefore valid in every region where $b\geq0$, and if $b\geq0$ everywhere the whole equatorial slice is embedded in Euclidean space. Where $b<0$ the function $z(r)$ is imaginary, and there the slice can be embedded only in a space with metric $dr^2+r^2d\varphi^2-dz^2$.

We consider that the spacetime~(\ref{MMTZ}) is sourced by 
$$T^\alpha_\beta=\mathrm{diag}(-\rho(r),p_r(r),p_t(r),p_t(r)),$$ where $\rho(r)$, $p_r(r)$, 
and $p_t(r)$ are the energy density, radial pressure, and tangential pressure, respectively. Therefore, the Einstein equations are given by 
\begin{eqnarray}
\kappa \rho(r) &=& \frac{z'(r) \left( z'^3(r) + 2 z''(r)\, r + z'(r) \right)}{r^2 \left(1 + z'^2(r)\right)^2 }, \label{EA} \\[15pt]
\kappa p_r(r) &=& 2\left(\frac{1}{1+z'^2(r)}  \right) \frac{\phi'(r)}{r} -\frac{z'^2(r)}{r^2 \left(1 + z'^2(r)\right)}, \label{EB} \\[15pt]
\kappa p_t(r) &=& \left(\frac{1}{1+z'^2(r)}  \right) \left(\phi''(r)+\phi'^2(r)+\frac{\phi'(r)}{r} \right) - \nonumber \\[15pt] && \left(\frac{z'(r)\, z''(r)}{\left(1 + z'^2(r)\right)^2} \right) \left(\frac{1}{r}+\phi'(r) \right),  \label{EC} 
\end{eqnarray}
where $\prime$ and $\prime\prime$ denote the first and second derivatives with respect to the radial coordinate $r$, respectively. These expressions follow from the standard Einstein equations for metric~(\ref{MMT}) by replacing $b(r)$ with the embedding relation~(\ref{byz}), as shown in Appendix~\ref{app:Einstein_derivation}.

\subsection{Traversability Conditions within the $z(r)$ Framework}\label{SSA}
Since $z(r)$ determines $b(r)$ through Eq.~(\ref{byz}), it is not arbitrary. The constraints~(\ref{br0})--(\ref{cc}) and~(\ref{Asflat}) on $b(r)$ also restrict the choice of $z(r)$. We now formulate them as conditions on the embedding function.

\subsubsection{Divergence of the first derivative $z^\prime(r)$ at the throat}
From conditions~(\ref{br0}) and~(\ref{z(r)}), we conclude that the first derivative of the embedding function $z(r)$ must be infinite at the throat, i.e., 
\begin{eqnarray} 
\frac{dz(r_0)}{dr} \rightarrow \pm \infty. \label{limitdez(r)} 
\end{eqnarray}

\subsubsection{The flare-out condition for $z(r)$}
From the flare-out condition in the form~(\ref{rdez}), or in the form~(\ref{flareout}), we also obtain a constraint for the embedding function $z(r)$. Substituting Eq.~(\ref{byz}) into Eq.~(\ref{flareout}), we obtain 
\begin{eqnarray} 
\frac{z^{\prime \prime}}{z^{\prime 3}}<0, \label{flareout 2} 
\end{eqnarray}
where $z^{\prime}=\frac{dz(r)}{dr}$ and $z^{\prime \prime} =\frac{d^2z(r)}{dr^2}$.

\subsubsection{The location of the wormhole throat}
To construct a wormhole geometry, it is essential to understand the behavior of the embedding function near the throat, i.e., at $z(r_0)$. For this purpose, we analyze the behavior of the shape function in the neighborhood of the throat by expanding it to first order
\begin{eqnarray} b(r)=r_0+b^{\prime}(r_0)(r-r_0)+O((r-r_0)^2). 
\end{eqnarray} 
As expected, condition~(\ref{br0}) is satisfied. Substituting this expansion of $b(r)$ into Eq.~(\ref{z(r)2}) and factoring the denominator as $r - b(r) = (r - r_0)[1 - b'(r_0)] + O((r - r_0)^2)$, we obtain
\begin{equation}
\left(\frac{dz}{dr}\right)^2 = \frac{r_0 + b'(r_0)(r - r_0) + O((r - r_0)^2)}{(r - r_0)[1 - b'(r_0)] + O((r - r_0)^2)}.
\end{equation}
In the numerator, the leading term is $r_0$ since $|b'(r_0)(r - r_0)/r_0| \ll 1$ for $|r - r_0| \ll r_0$. Similarly, in the denominator, the term $(r - r_0)[1 - b'(r_0)]$ dominates over $O((r - r_0)^2)$ as $r \to r_0$. Retaining only these dominant contributions yields
\begin{eqnarray} 
\left(\frac{dz}{dr}\right)^2 \approx \frac{r_0}{(r-r_0)(1-b^{\prime}(r_0))}, \label{res}
\end{eqnarray} 
and by taking into account condition~(\ref{flareout}), which requires $b'(r_0) < 1$ at the throat, we ensure that the denominator remains positive and well-defined. From Eq.~\eqref{res}, we obtain
\begin{equation}
\frac{dz}{dr} \propto \frac{1}{\sqrt{r - r_0}}, \label{resss}
\end{equation}
which clearly diverges as $r \to r_0$, in agreement with Eq.~(\ref{limitdez(r)}).

Integrating Eq.~\eqref{res}, we obtain
\begin{equation}
z(r) = \pm 2 \sqrt{\frac{r_0}{1 - b'(r_0)}}\,\sqrt{r - r_0} + C_0,
\label{eq:z_solution}
\end{equation}
where $C_0$ is an integration constant that specifies the position of the throat along the $z$-axis. Evaluating at the throat gives
\begin{equation}
z(r_0) = C_0.
\label{eq:throat_position}
\end{equation}
Thus, the throat is located at a well-defined and finite position in the embedding diagram, confirming that it cannot lie at infinity. A vertical shift $z\to z+\mathrm{const}$ changes the value of $C_0$ but not the spacetime geometry.

\subsubsection{Limiting behavior of $z''/z'^3$ at the throat} 
Furthermore, the limiting behavior of $z''/z'^3$ determines the finiteness of physical quantities such as the energy density $\rho$ and tangential pressure $p_t$ at the throat. From Eq.~\eqref{eq:z_solution}, we compute
\begin{eqnarray}
z' = \pm \frac{1}{\sqrt{r - r_0}}\sqrt{\frac{r_0}{1 - b'(r_0)}}, \\ \quad z'' = \mp \frac{1}{2(r - r_0)^{3/2}}\sqrt{\frac{r_0}{1 - b'(r_0)}},
\end{eqnarray}
and therefore
\begin{equation}
\lim_{r \to r_0} \frac{z''}{z'^3} = -\frac{1 - b'(r_0)}{2r_0}, \label{FO en la garganta}
\end{equation}
which is finite and well-defined. These expressions assume $b'(r_0)<1$. The limiting case $b'(r_0)=1$, in which the ratio vanishes at the throat, is discussed in Subsection~\ref{criteria}.

\subsubsection{The proper radial distance}
On the other hand, within the embedding formalism, constraint~\eqref{cc} is automatically satisfied because the metric~\eqref{MMTZ} always has a positive radial component, $g_{rr} > 0$. Indeed, $g_{rr} = \frac{1}{1 - b(r)/r} > 0$, immediately implies $b(r)/r < 1$, which is precisely constraint~\eqref{cc}.

\subsubsection{Asymptotic flatness condition}
Finally, we note that if one requires the wormhole to be asymptotically 
flat, then condition~(\ref{Asflat}) implies that
\begin{equation}
\lim_{r \to \infty} \frac{dz}{dr} = 0, 
\qquad 
\lim_{r \to \infty} \phi(r) = 0 \; (\text{or constant}),
\label{asint plana}
\end{equation}
so that the spacetime metric approaches the Minkowski form at large radii.  
The first relation follows from $b(r)/r \to 0$ through Eq.~(\ref{z(r)}),  
while the second ensures that $g_{tt}=-e^{2\phi(r)} \to -1$, after rescaling $t$ if the constant is not zero.

\subsection{Geometry-matter correspondence at the throat}
In this subsection, we establish general relationships between the geometric properties of any embedding function $z(r)$ and the corresponding energy-momentum tensor components at the throat. 

To derive these general relationships, we analyze the Einstein equations~(\ref{EA})--(\ref{EC}) in the limit where the embedding function satisfies the throat condition $z'(r_0) \to \infty$. Starting with the energy density, Eq.~(\ref{EA}) can be rewritten by dividing both numerator and denominator by $ z'^{4}(r)$ and performing algebraic simplification as
\begin{equation}
\kappa\rho(r) = \frac{1 + \frac{2z''(r)r}{z'^3(r)} + \frac{1}{z'^2(r)}}{r^2\left(1 + \frac{1}{z'^2(r)}\right)^2}. \label{eqrho}
\end{equation}
At the throat, where $z'(r_0) \to \infty$, we have $\frac{1}{z'^2(r_0)} \to 0$, so that $(1 + 1/z'^2(r_0))^2 \to 1$ and the term $1/z'^2(r_0)$ in the numerator vanishes, yielding
\begin{equation}
\kappa\rho(r_0) \to \frac{1 + \frac{2z''(r_0)r_0}{z'^3(r_0)}}{r_0^2}. \label{limiteFOC}
\end{equation}

A similar relationship holds for the tangential pressure. Rewriting Eq.~(\ref{EC}) by dividing numerator and denominator of the second term by $z'^4(r)$ and performing algebraic simplification, we obtain
\begin{eqnarray}
\kappa p_t(r) = \frac{1}{1+z'^2(r)} \left(\phi''(r)+\phi'^2(r)+\frac{\phi'(r)}{r} \right) - \nonumber \\ \frac{z''(r)}{z'^3(r) \left(1 + \frac{1}{z'^2(r)}\right)^2}\left(\frac{1}{r}+\phi'(r) \right). \,\,\,\,\,\,\,\,\,\, \label{eqpt}
\end{eqnarray}
Taking the limit $z'(r_0)\to\infty$, the first term vanishes since $1/(1+z'^2(r_0)) \to 0$, while in the second term $(1 + 1/z'^2(r_0))^2 \to 1$. Thus, we obtain
\begin{equation}
\kappa p_t(r_0) \to -\frac{z''(r_0)}{z'^3(r_0)}
\left(\frac{1}{r_0}+\phi'(r_0)\right),
\label{limitepl}
\end{equation}
where the derivatives $\phi'(r)$ and $\phi''(r)$ are assumed to remain finite at the throat, so that the first term of Eq.~(\ref{eqpt}) vanishes there. The tangential pressure is then finite if and only if $z''/z'^3$ has a finite limit.

For the radial pressure, Eq.~(\ref{EB}), we rewrite the second term by dividing its numerator and denominator by $z'^2(r)$, which yields
\begin{eqnarray}
\kappa p_r(r) &=& 2\left(\frac{1}{1+z'^2(r)}  \right) \frac{\phi'(r)}{r} -\frac{1}{r^2 \left(1 + \frac{1}{z'^2(r)}\right)}.
\end{eqnarray} 
In the limit $z'(r_0) \to \infty$, the first term vanishes since $1/(1+z'^2(r_0)) \to 0$, while in the second term $1/(1+1/z'^2(r_0)) \to 1$. Therefore, we obtain at the throat
\begin{equation}
\kappa p_r(r_0) \to -\frac{1}{r_0^2}, \label{limitepr}
\end{equation}
  which is finite under the same assumption on $\phi'(r)$.  

Equations~(\ref{limiteFOC}),(\ref{limitepl}) and~(\ref{limitepr}) establish a fundamental geometry-matter correspondence at the throat. Both the energy density and tangential pressure depend explicitly on the ratio $z''(r_0)/z'^3(r_0)$, while the radial pressure is independent of this geometric quantity, depending only on the throat radius. Consequently, when this ratio diverges, both $\rho(r_0)$ and $p_t(r_0)$ become singular, whereas $p_r(r_0)$ remains finite regardless of the embedding function's behavior. Within the Einstein field equations, this ratio is therefore a general diagnostic for matter finiteness, applicable to any embedding function $z(r)$ that satisfies the throat condition $z'(r_0)\to\infty$.

Table~\ref{tab:constraints} summarizes the complete correspondence between the traditional Morris-Thorne constraints and their reformulations within the embedding function formalism.

\begin{table*}[t]
\centering
\caption{Correspondence between Morris--Thorne wormhole constraints formulated in terms of the shape function $b(r)$ and their equivalent expressions using the embedding function $z(r)$ for traversable wormhole geometries.}
\label{tab:constraints}
\begin{tabular}{lcc}
\hline
\textbf{Constraint} & \textbf{Morris-Thorne} & \textbf{Embedding Function} \\
\hline
1. Throat location & $b(r_0) = r_0$ &   \\
& $\frac{dz}{dr} = \pm \left(\frac{b(r)}{r - b(r)}\right)^{1/2}$ & $z^\prime(r_0) \rightarrow \pm \infty$\\ 
\hline
2. Flare-out condition & $\displaystyle\frac{b(r) - rb'(r)}{2b^2(r)} > 0$ &   \\
& or $\frac{d^2r}{dz^2} > 0$ & $\displaystyle\frac{z''}{z'^3} < 0$ \\
\hline
3. Proper distance (real) & $\displaystyle\frac{b(r)}{r} \leq 1$ & $\displaystyle1+z'^2 \geq 0$ \\
&  & is always satisfied \\
\hline
4. Asymptotic flatness & $\displaystyle\lim_{r \to \infty} \frac{b(r)}{r} \to 0$ & $\displaystyle\lim_{r \to \infty} \frac{dz(r)}{dr} \to 0$ \\
& &  \\
\hline
5. Energy density at the throat & $\displaystyle\kappa\rho(r_0)=\frac{b'(r_0)}{r_0^2}$ & $\displaystyle\kappa\rho(r_0) \to \frac{1 + \frac{2z''(r_0)r_0}{z'^3(r_0)}}{r_0^2}$ \\
& &  \\
\hline
6. Radial pressure at the throat & $\displaystyle\kappa p_r(r_0)=-\frac{1}{r_0^2}$ & $\displaystyle\kappa p_r(r_0) \to -\frac{1 }{r_0^2}$ \\
& &  \\
\hline
7. Tangential pressure at the throat & $\displaystyle\kappa p_t(r_0) = \frac{1-b'(r_0)}{2r_0}\left[\phi'(r_0) + \frac{1}{r_0}\right]$ & $\displaystyle\kappa p_t(r_0) \to -\frac{z''(r_0)}{z'^3(r_0)}\left[\phi'(r_0) + \frac{1}{r_0}\right]$ \\
& &  \\
\hline
\end{tabular}
\end{table*}

\subsection{General criteria from the embedding function}\label{criteria}

The relations of the previous subsection refer to the throat. We now derive further properties, local and global, that can be read from $z(r)$ before computing $b(r)$ or the matter content. They hold for any embedding function and do not rely on the examples studied in the following sections.

\subsubsection{The profile $r(z)$ as a single generating function}\label{inverse}

For a wormhole with one throat, the function $z(r)$ is two-valued, with one branch on each side of the throat, and its slope diverges there. With $N$ throats it has $2N$ branches, and its slope diverges at every minimum and maximum of $r$. The inverse $r(z)$, which we call the \emph{profile} of the wormhole, has neither problem. The curve $r(z)$ generates the embedding surface when it is rotated about the $z$ axis. It is a single function that covers the whole wormhole, and each throat is one of its minima. Using $z$ as the radial coordinate, metric~(\ref{MMTZ}) becomes
\begin{equation}
ds^2=-e^{2\phi}dt^2+P\,dz^2+r^2(z)\,d\Omega^2, \qquad P\equiv1+\dot r^{\,2}, \label{metricz}
\end{equation}
where a dot denotes $d/dz$. The component $g_{zz}=P$ equals one at the throat, which shows explicitly that the divergence of $g_{rr}$ is due only to the coordinate $r$. The proper radial distance $l$ satisfies $dl^2=dz^2+dr^2=P\,dz^2$. It is therefore the length measured along the curve $r(z)$, whereas $z$ is the height measured along the axis of the embedding surface. The two coordinates agree to first order at the minima and maxima of $r(z)$, where $P=1$, and differ elsewhere. Every profile $r(z)$ gives a function $r(l)$, but a function $r(l)$ gives a real profile only if $|dr/dl|\leq1$, which is equivalent to $b\geq0$. Since $l$ and $z$ are different coordinates, the same function used as $r(z)$ or as $r(l)$ gives two different geometries. For example, $r=r_0+Kz^2$ is asymptotically flat for every $K>0$, whereas $r=r_0+Kl^2$ has $|dr/dl|>1$, and hence $b<0$, for $l>1/(2K)$. The profile is related to the shape function and to the embedding function by
\begin{equation}
b=\frac{r}{1+\dot r^{\,2}}, \qquad \frac{z''}{z'^3}=-\ddot r, \label{dictionary}
\end{equation}
so that the ratio that controls the matter at the throat is, up to a sign, the second derivative of the profile. The Einstein equations take the form
\begin{eqnarray}
\kappa\rho&=&\frac{1}{r^2P}-\frac{2\ddot r}{rP^2}, \label{rhoz}\\
\kappa p_r&=&-\frac{1}{r^2P}+\frac{2\dot r\dot\phi}{rP}, \label{prz}\\
\kappa p_t&=&\frac{\ddot r}{rP^2}+\frac{1}{P}\left(\ddot\phi+\dot\phi^2+\frac{\dot r\dot\phi}{r}\right)-\frac{\dot r\ddot r\dot\phi}{P^2}. \label{ptz}
\end{eqnarray}

This form is especially useful when the geometry has several throats. The throats are the minima of $r(z)$, and the maxima between them are spheres of locally maximal radius, or anti-throats. It is then enough to choose one smooth and positive function $r(z)$ with the desired minima, for example a polynomial. This function, the metric~(\ref{metricz}) and Eqs.~(\ref{rhoz})--(\ref{ptz}) are regular in the whole space if $\phi(z)$ is also smooth, and no matching between regions is needed. By contrast, $r$ is not a good coordinate at the throats and anti-throats, where $g_{rr}$ diverges, and the shape function needs a different branch in each region where $r$ is monotonic. An example is the two-throat wormhole of Ref.~\cite{TwoThroats}. For $\phi=0$, Eqs.~(\ref{rhoz}) and~(\ref{prz}) give
\begin{equation}
\kappa(\rho+p_r)=-\frac{2\ddot r}{rP^2}, \label{necz}
\end{equation}
so the sign of $\ddot r$ decides at each point whether the radial null energy condition holds. At throats and anti-throats, where $\dot r=0$, one has $\kappa(\rho+p_r)=-2\ddot r/r$ for any regular $\phi$. The equivalent statement in terms of the proper radial distance is given in Ref.~\cite{LoboN}.

A further advantage is that the embedding is guaranteed for the whole equatorial slice. When a wormhole is generated from $b(r)$, the existence of the embedding must be checked afterwards, and it can fail in part of the space. This occurs where $b(r)<0$, because Eq.~(\ref{z(r)2}) then gives $(dz/dr)^2<0$. Here the surface is prescribed from the outset. If $r(z)$ is a smooth positive function in its whole range, the slice $t=\mathrm{const}$, $\theta=\pi/2$, with all its throats and its asymptotic regions, is a complete surface of revolution in $\mathbb{R}^3$ without self-intersections.
Table~\ref{tab:three} compares the three generating functions. With $z(r)$ the matter at the throat is obtained from limits in which $z'\to\infty$, whereas with $r(z)$ it is enough to set $\dot r=0$ in Eqs.~(\ref{rhoz})--(\ref{ptz}). The profile also has a restriction. Each value of $z$ must correspond to a single value of $r$. This fails, for example, for the closed geometries mentioned in Sec.~\ref{SectionIII}, where $z(r)$ reaches a maximum and returns to its initial value, so that the embedding surface has the shape of a torus.

\begin{table}[h]
\centering
\caption{Comparison of the three generating functions. The last three rows give the condition that defines each property. NEC denotes the radial null energy condition, $\rho+p_r\geq0$, with $\phi=0$.}
\label{tab:three}
\footnotesize\setlength{\tabcolsep}{3pt}
\begin{tabular}{lccc}
\hline\hline
 & $b(r)$ & $z(r)$ & $r(z)$ \\
\hline
Embedding surface & integral, if $b\geq0$ & given & given \\
At the throat & $g_{rr}\to\infty$ & $g_{rr}\to\infty$ & $g_{zz}=1$ \\
Two throats & 2 functions & 4 branches & 1 function \\
\hline
Throat & $b=r$ & $z'\to\pm\infty$ & $\dot r=0$ \\
Degenerate throat & $b'=1$ & $z''/z'^3\to0$ & $\ddot r=0$ \\
NEC violated & $b-rb'>0$ & $z''/z'^3<0$ & $\ddot r>0$ \\
\hline\hline
\end{tabular}
\end{table}

\subsubsection{Types of throat}\label{types}

The limit of $z''/z'^3$ as $r\to r_0^+$ distinguishes three situations, summarized in Table~\ref{tab:throats}. If the limit is $-\infty$, the energy density and the tangential pressure diverge. If it is finite and negative, the throat is \emph{nondegenerate}, $b'(r_0)<1$, and the matter is finite. The third possibility is that the ratio is negative for $r>r_0$ but tends to zero at the throat. In that case $\ddot r=0$ at the minimum of $r(z)$, with $\ddot r>0$ on both sides. The areal radius still has a minimum and the surface still opens outward, but more slowly than in the usual case. We call this throat \emph{degenerate}. Equations~(\ref{limiteFOC}), (\ref{limitepl}) and~(\ref{limitepr}) then give
\begin{equation}
\kappa\rho(r_0)=-\kappa p_r(r_0)=\frac{1}{r_0^2}, \qquad p_t(r_0)=0, \label{degmatter}
\end{equation}
so that $\rho+p_r=0$ at the throat itself. For $\phi=0$ the violation of the null energy condition occurs on both sides of it, by Eq.~(\ref{necz}). Degenerate throats are not specific to the present method. Since $dl=\sqrt{P}\,dz$, the second derivative of $r$ with respect to the proper radial distance is
\begin{equation}
\frac{d^2r}{dl^2}=\frac{\ddot r}{P^2},
\end{equation}
which is equal to $\ddot r$ at a throat, where $P=1$. A throat that is degenerate in one description is therefore degenerate in the other. Degenerate throats were also considered in the analysis of generic static wormholes without any symmetry of Ref.~\cite{HochbergVisser}, where the throat is a surface of minimal area. In that language a throat with $r-r_0\propto z^{2N}$ satisfies the $N$-fold degenerate flare-out condition, and the null energy condition is violated in a region around it, as found here for $\phi=0$. Two examples are known in terms of $r(l)$. In the generalized Ellis--Bronnikov wormholes~\cite{KarEB}, $r(l)=(r_0^n+l^n)^{1/n}$ with $n$ even, the throat is degenerate for $n>2$. In the wormholes of Ref.~\cite{LoboN}, a degenerate throat appears when two throats merge into one. We find both situations below, the first in the power-law family of Sec.~\ref{SectionPL} and the second in Sec.~\ref{SectionTT}.

 The flare-out condition~(\ref{flareout 2}), imposed at the throat itself, excludes degenerate throats, although the surface also opens outward in that case. A condition that includes both nondegenerate and degenerate throats is
\begin{equation}
\frac{z''}{z'^3}<0 \;\; \text{for } r_0<r<r_0+\epsilon, \qquad \left|\lim_{r\to r_0^+}\frac{z''}{z'^3}\right|<\infty, \label{genflare}
\end{equation}
for some $\epsilon>0$.  The first part requires the surface to open outward immediately outside the throat, and the second one requires the matter to be finite at the throat. If the ratio is also required to be negative at $r=r_0$, only nondegenerate throats remain.

\begin{table}[h]
\centering
\caption{Types of throat according to the limit of $z''/z'^3$ as $r\to r_0^+$, with $z''/z'^3<0$ for $r>r_0$ and regular $\phi(r)$. The Kretschmann scalar is denoted by $\mathcal K$.}
\label{tab:throats}
\footnotesize\setlength{\tabcolsep}{3pt}
\begin{tabular}{lccc}
\hline\hline
Limit of $z''/z'^3$ & $b'(r_0)$ & $\rho(r_0)$, $p_t(r_0)$, $\mathcal K(r_0)$ & Throat \\
\hline
$-\infty$ & $-\infty$ & divergent & singular \\
finite, negative & $<1$ & finite & nondegenerate \\
$0$ & $1$ & finite & degenerate \\
\hline\hline
\end{tabular}
\end{table}

\subsubsection{Rescaling of the embedding function}\label{rescaling}

If $z(r)$ describes a wormhole, so does $\lambda z(r)$ for any constant $\lambda>0$. The throat radius, the sign of $z''/z'^3$ and the asymptotic flatness do not change, while
\begin{equation}
\frac{z''}{z'^3}\;\to\;\frac{1}{\lambda^2}\,\frac{z''}{z'^3}, \qquad b\;\to\;\frac{\lambda^2r\,z'^2}{1+\lambda^2z'^2}. \label{scaling}
\end{equation}
Every embedding function therefore generates a one-parameter family of wormholes with the same throat radius. From Eq.~(\ref{limiteFOC}), the energy density at the throat becomes
\begin{equation}
\kappa\rho(r_0)=\frac{1}{r_0^2}\left[1-\frac{2r_0}{\lambda^2}\left|\frac{z''(r_0)}{z'^3(r_0)}\right|\right], \label{rhoscaled}
\end{equation}
and it is positive for
\begin{equation}
\lambda^2>2r_0\left|\frac{z''(r_0)}{z'^3(r_0)}\right|. \label{lambdacrit}
\end{equation}
Hence any wormhole with finite matter at the throat can be deformed, by stretching its embedding surface along $z$, into one with positive energy density there. For example, the Ellis--Bronnikov embedding function $z=r_0\,\mathrm{arccosh}(r/r_0)$ has $z''(r_0)/z'^3(r_0)=-1/r_0$ and $\kappa\rho(r_0)=-1/r_0^2$, and its density at the throat becomes positive for $\lambda^2>2$. The rescaling does not remove the violation of the null energy condition. At a nondegenerate throat $\kappa(\rho+p_r)=2z''/(r_0z'^3)$, which decreases in magnitude as $\lambda^{-2}$ but remains negative.

\subsubsection{Energy density and growth of $z(r)$}\label{growth}

A positive density at the throat does not imply a positive density everywhere. Since $\kappa\rho=b'/r^2$ for any $\phi(r)$, integration from the throat outward gives
\begin{equation}
\kappa\int_{r_0}^{r}\rho\,\bar r^{\,2}d\bar r=b(r)-r_0 . \label{massint}
\end{equation}
If $\rho\geq0$ for all $r\geq r_0$, then $b(r)\geq r_0$, and Eq.~(\ref{byz}) gives $r z'^2\geq r_0(1+z'^2)$, that is, $(r-r_0)z'^2\geq r_0$. Hence $|z'|\geq\sqrt{r_0/(r-r_0)}$ for $r>r_0$, and integrating from the throat we obtain
\begin{equation}
|z(r)-z(r_0)|\;\geq\;2\sqrt{r_0(r-r_0)} . \label{flammbound}
\end{equation}
The right-hand side is the Flamm paraboloid, that is, the embedding of the spatial section of the Schwarzschild geometry, for which $b=r_0$ and $\rho=0$. Therefore, \emph{the energy density can be nonnegative everywhere only if the embedding surface nowhere lies below the Flamm paraboloid with the same throat radius}. The condition is necessary but not sufficient. In a geometry with several throats it applies to each exterior region, from the outermost throat to infinity. 

\begin{figure}[h]
\centering
\includegraphics[width=0.42\textwidth]{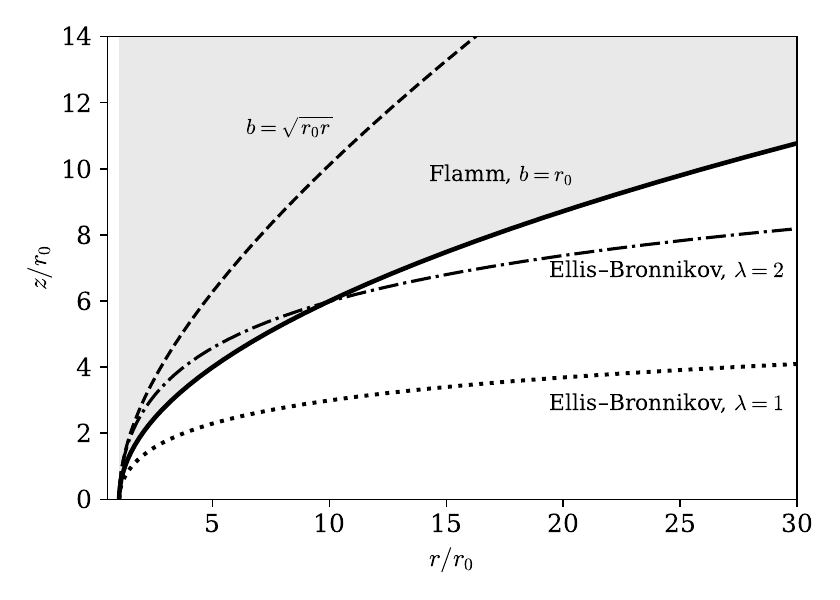}
\caption{Upper half ($z\geq0$) of several embedding functions compared with the Flamm paraboloid of the same throat radius (solid line, $\rho=0$). A wormhole with $\rho\geq0$ everywhere must lie in the shaded region or on its boundary, as does the case $b=\sqrt{r_0r}$ of Ref.~\cite{Lobo2005} (dashed line). The Ellis--Bronnikov function (dotted line) lies below the paraboloid. Stretching it by a factor $\lambda=2$ (dot--dashed line) makes the density positive at the throat but not everywhere.}
\label{fig:flamm}
\end{figure}

The bound also restricts the asymptotic behavior. If $|z(r)|$ grows more slowly than $\sqrt r$, inequality~(\ref{flammbound}) fails at large $r$ and the energy density must be negative somewhere, whatever its sign at the throat and whatever the redshift function. No value of $\lambda$ in Eq.~(\ref{scaling}) can avoid this, because the rescaling does not change the growth law. Figure~\ref{fig:flamm} shows the bound for four simple cases. The Ellis--Bronnikov function grows only logarithmically. For $\lambda=2$ one has $b=4r_0^2r/(r^2+3r_0^2)$. The density is positive at the throat but negative for $r>\sqrt3\,r_0$, and the curve falls below the paraboloid at $r\approx9.9\,r_0$.

The Flamm paraboloid also separates the two signs of the density at the throat. Its profile is $r=r_0+z^2/(4r_0)$, so that $z''/z'^3=-\ddot r=-1/(2r_0)$. By Eq.~(\ref{limiteFOC}), $\rho(r_0)>0$ if and only if the surface opens at the throat more slowly than this paraboloid, i.e., $|z''(r_0)/z'^3(r_0)|<1/(2r_0)$. This condition concerns only the throat and does not fix the sign of the density elsewhere, as the Ellis--Bronnikov function with $\lambda=2$ shows. Wormholes with $\rho>0$ in the whole space do exist, for example the case $b=\sqrt{r_0r}$ of Fig.~\ref{fig:flamm} and the paraboloids of Sec.~\ref{SectionPL} with $4Kr_0<1$. The condition that ensures $\rho>0$ at every point is derived in the next subsection.

\subsubsection{Wormholes supported by phantom matter}\label{phantomsec}

The comparison with the Flamm paraboloid can also be used to construct solutions. From Eq.~(\ref{rhoz}), $\rho>0$ at a point if and only if
\begin{equation}
\ddot r<\frac{1+\dot r^{\,2}}{2r}. \label{flammlocal}
\end{equation}
The equality holds for $r=r_s+(z-z_s)^2/(4r_s)$ with constant $r_s$ and $z_s$, that is, for the Flamm paraboloids. The density is therefore positive where the profile curves less than the Flamm paraboloid that is tangent to it at that point. Unlike the bound~(\ref{flammbound}), this condition is necessary and sufficient. It holds for any redshift function.

Matter is of phantom type where $\rho>0$ and $p_r/\rho<-1$, that is, where $\rho>0$ and $\rho+p_r<0$. For $\phi=0$, by Eq.~(\ref{necz}), the second condition is $\ddot r>0$. The wormhole is thus supported by phantom matter in the whole space if and only if
\begin{equation}
0<\ddot r<\frac{1+\dot r^{\,2}}{2r} \label{phantomcrit}
\end{equation}
for all $z$. Under the rescaling $z\to\lambda z$ the second inequality becomes
\begin{equation}
\lambda^2>2r\ddot r-\dot r^{\,2}. \label{phantomlambda}
\end{equation}
Hence, if $\ddot r>0$ everywhere and $2r\ddot r-\dot r^{\,2}$ has an upper bound, it is enough to stretch the embedding surface to obtain a phantom wormhole. In terms of the shape function, condition~(\ref{phantomcrit}) reads $0<b'<b/r$. The first inequality is the usual requirement of positive density in phantom wormholes~\cite{Lobo2005,LoboStab}. The asymptotically flat phantom wormholes of Ref.~\cite{Lobo2005}, $b=r_0(r/r_0)^{-1/\omega}$ with $\phi$ constant and $p_r=\omega\rho$, $\omega<-1$, satisfy condition~(\ref{phantomcrit}) for every $\omega$. The case $b=\sqrt{r_0r}$ of Fig.~\ref{fig:flamm} is the member $\omega=-2$. For the Ellis--Bronnikov profile $r=r_0\cosh(z/r_0)$ the quantity $2r\ddot r-\dot r^{\,2}$ is not bounded, and no stretching is sufficient. If phantom matter is required only at the throat, any wormhole with a nondegenerate throat can be stretched to obtain it. 

\subsubsection{Integrated violation of the null energy condition}\label{total}

The equatorial slice $t=\mathrm{const}$, $\theta=\pi/2$ is the surface that is embedded in Euclidean space and that the function $z(r)$ describes. Its area element is $dA=2\pi r\sqrt P\,dz$. It is therefore natural to integrate $\rho+p_r$ over this surface. For any regular redshift function, Eqs.~(\ref{rhoz}) and~(\ref{prz}) give
\begin{eqnarray}
\kappa(\rho+p_r)&=&-\frac{2}{rP}\left(\frac{\ddot r}{P}-\dot r\dot\phi\right) \nonumber \\
&=&-\frac{2e^{\phi}}{r\sqrt P}\,\frac{d}{dz}\left(e^{-\phi}\,\frac{\dot r}{\sqrt P}\right). \label{necphi}
\end{eqnarray}
Multiplying by $e^{-\phi}dA$, the integrand becomes an exact derivative,
\begin{equation}
\int(\rho+p_r)\,e^{-\phi}\,dA=-\frac{4\pi}{\kappa}\left[e^{-\phi}\,\frac{\dot r}{\sqrt{1+\dot r^{\,2}}}\right]_{z_-}^{z_+}, \label{intlimits}
\end{equation}
where $z_\pm$ are the values of $z$, finite or infinite, reached as $r\to\infty$ on the two sides. The quantity $\dot r/\sqrt{1+\dot r^{\,2}}$ is the sine of the angle between the curve $r(z)$ and the $z$ axis. If the two sides are asymptotically flat, $\dot r\to\pm\infty$ and this quantity tends to $\pm1$. If $\phi\to\phi_\pm$ on the two sides, we obtain
\begin{equation}
\int(\rho+p_r)\,e^{-\phi}\,dA=-\frac{4\pi}{\kappa}\left(e^{-\phi_+}+e^{-\phi_-}\right). \label{invphi}
\end{equation}

The result depends only on the asymptotic values of $\phi$. It does not depend on the profile, on the throat radius, on the number of throats or on the form of $\phi$ between the two sides. If $\phi$ tends to the same value on both sides, this value can be set to zero by rescaling $t$, and the integral equals $-8\pi/\kappa$. Since the right-hand side of Eq.~(\ref{invphi}) is negative, $\rho+p_r$ must be negative somewhere. A redshift function changes the location of the exotic matter, but it cannot remove it.

The number of throats does not matter because $\dot r=0$ at every throat and anti-throat. The region between two consecutive throats gives no net contribution, since the negative part of the integral near the throats is compensated exactly by the positive part around the anti-throat. Only the two exterior regions contribute, with $-(4\pi/\kappa)e^{-\phi_\pm}$ each.

In the particular case $\phi=0$,
\begin{equation}
\int(\rho+p_r)\,dA=-\frac{8\pi}{\kappa}. \label{invariant}
\end{equation}
This is a consequence of the Gauss--Bonnet theorem, since for $\phi=0$ the quantity $\kappa(\rho+p_r)$ is twice the Gaussian curvature of the embedding surface. Integrals with other weights, such as the volume integral of Ref.~\cite{Visser2003}, do depend on $z(r)$.

\subsubsection{Scope of the method}\label{scope}

Since $b=rz'^2/(1+z'^2)$, a real embedding function always gives $0\leq b<r$ outside the throat. Two situations must be distinguished. If $z(r)$ is real from $r_0$ to infinity, the whole equatorial slice is embedded in Euclidean space. If $z(r)$ is real only for $r_0\leq r\leq r_*$, there are two possibilities, because $b$ is continuous. If $z'\to\infty$ at $r_*$, then $b(r_*)=r_*$, the sphere $r=r_*$ has maximal radius and the space closes there, as for $c<0$ in Sec.~\ref{SectionIII}. The whole slice is then embedded, as a closed surface. If instead $z'\to0$ at $r_*$, then $b(r_*)=0$, and the space continues beyond $r_*$ with $b<0$, where it cannot be embedded in Euclidean space. The embedding function then describes only the region $r\leq r_*$, which contains the throats. The criteria at the throat and the pointwise criteria apply there without changes. Equation~(\ref{intlimits}) holds between any two values of $z$ in that region, but the value~(\ref{invphi}) requires the two asymptotic regions to be embedded. Since $b(r_0)=r_0>0$, a region with $b<0$ also requires $b'<0$, and hence $\rho<0$, somewhere. The redshift function is not fixed by the embedding and must be chosen separately.

In summary, the behavior of $z(r)$ near the throat determines the type of throat and the matter it contains, while its growth at large $r$ determines whether the energy density can be nonnegative everywhere.

\subsection{Regularity and geodesic completeness}\label{regularity}

If $r(z)>0$ and $\phi(z)$ are regular functions, the curvature is finite in the whole wormhole, as shown in Appendix~\ref{app:curvature}. If in addition the two sides are asymptotically flat and $\phi$ tends to a constant on each of them, the spatial section is complete and $e^{-2\phi}$ is bounded, and the spacetime is geodesically complete by Theorem~2.1 of Ref.~\cite{Sanchez2004}. The components of the Riemann tensor given in the appendix also determine the tidal forces on a traveler~\cite{Morris 1}. For $\phi=0$ the radial tidal force vanishes, and the lateral one is proportional to $\ddot r$ and to the square of the velocity.

\subsection{Comparison with standard construction methods}
\label{subsec:comparison_methods}

In the standard approach~\cite{Morris 1,Morris 2} the shape function $b(r)$ is prescribed. Every real $z(r)$ determines a function $b(r)$ through Eq.~(\ref{byz}), and every $b(r)\geq0$ determines a function $z(r)$ up to a constant, so the two methods describe the same geometries when the embedding exists. The difference is in what can be read directly from the generating function. The type of throat, the sign of the density and the location of the exotic matter follow from the form of the surface. Which function is simpler depends on the case. The logarithmic embedding function studied in Sec.~\ref{SectionIII} is much simpler than the shape function it generates, whereas for $b(r)=r_0\,e^{1-r/r_0}$ the integral of Eq.~(\ref{z(r)}) has no closed form and must be evaluated numerically.

The profile $r(z)$ has further advantages over $b(r)$. As shown in Subsection~\ref{inverse}, a single regular profile describes the whole wormhole, whatever the number of throats. The areal radius as a function of the proper radial distance, used in Ref.~\cite{LoboN}, shares this property. The specific feature of $r(z)$ is that it is the embedding surface itself, and that $g_{zz}$ and the matter components follow from it by differentiation and algebraic operations.

In the thin-shell construction of Visser~\cite{Visser}, two copies of a known spacetime are cut and joined at a surface, and the matter located there is determined by the junction conditions~\cite{Israel1966}. The bulk can then be vacuum, but the geometry is not smooth at the junction. The present method gives smooth geometries with a continuous matter distribution. They can also be used as interior regions and matched to an exterior vacuum.

\section{Application I: logarithmic embedding functions}\label{SectionIII}

As a first application we take the logarithmic embedding function proposed by Rueda et al.~\cite{Rueda}. We use it only to illustrate the method. We place it in a wider family, and we read from $z(r)$ properties of the solution that are not stated in that work.

\subsection{Generating function and type of throat}

\begin{figure}[h]
\centering
\includegraphics[width=0.4\textwidth]{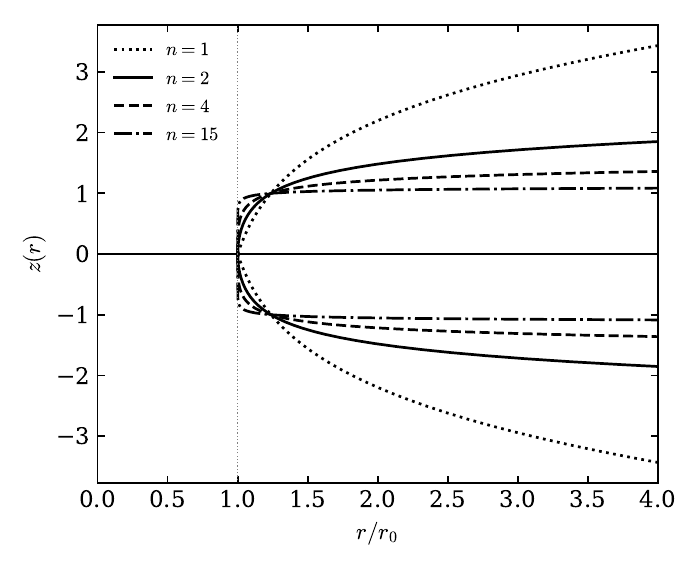}
\caption{Embedding functions~(\ref{zderfinal}) for $b=5r_0^2$, $c=r_0^2$, $C=r_0=1$ and $n=1$ (dotted), $n=2$ (solid), $n=4$ (dashed) and $n=15$ (dot--dashed). The four curves look similar, but for $n=1$ the slope at $r_0$ is finite and there is no throat, for $n=2$ the throat is nondegenerate, and for $n=4$ and $n=15$ it is degenerate.}
\label{zdergeneral}
\end{figure}

Consider the family
\begin{equation}
z(r)=\pm C\left[\ln H(r)\right]^{1/n}, \label{zderfinal}
\end{equation}
with
\begin{equation}
H(r)=1+\frac{b}{r_0^2}\left(\frac{r}{r_0}-1\right)+\frac{c}{r_0^2}\left(\frac{r^2}{r_0^2}-1\right), \label{H(r)}
\end{equation}
where $C>0$ has dimensions of length, $b$ and $c$ have dimensions of length squared, and $n>0$. Since $H(r_0)=1$, the candidate throat is at $z(r_0)=0$. Near it, $\ln H\simeq H'(r_0)(r-r_0)$ with $H'(r_0)=(b+2c)/r_0^3$, so that $z$ is real for $r>r_0$ if
\begin{equation}
b+2c>0. \label{cbpar}
\end{equation}
The first derivative is
\begin{equation}
z'=\pm\frac{C}{n}\,(\ln H)^{\frac{1-n}{n}}\,\frac{H'}{H}, \label{derivada zder final}
\end{equation}
and the throat condition~(\ref{limitdez(r)}) requires $n>1$. With $u\equiv\ln H$, the ratio that controls the throat is
\begin{equation}
\frac{z''}{z'^3}=-\frac{n}{C^2}\,u^{\frac{n-2}{n}}\left[\frac{n-1}{u'}-\frac{n\,u\,u''}{u'^3}\right]. \label{flareout 2F}
\end{equation}
The second term in the brackets vanishes at the throat, where $u=0$, and therefore
\begin{equation}
\frac{z''}{z'^3}\simeq-\frac{n(n-1)r_0^3}{C^2(b+2c)}\,(\ln H)^{\frac{n-2}{n}} \qquad (r\to r_0^+). \label{flareout 2FA}
\end{equation}
The exponent $(n-2)/n$ fixes the type of throat according to Table~\ref{tab:throats}.
\begin{enumerate}[(i)]
\item For $1<n<2$ the ratio tends to $-\infty$. The energy density, the tangential pressure and the Kretschmann scalar diverge, and the throat is singular.
\item For $n=2$ the ratio is finite and negative,
\begin{equation}
\frac{z''(r_0)}{z'^3(r_0)}=-\frac{2r_0^3}{C^2(b+2c)}, \label{eqfoc}
\end{equation}
and the throat is nondegenerate.
\item For $n>2$ the ratio is negative for $r>r_0$ close to the throat and tends to zero at $r_0$. The throat is degenerate, with the matter content~(\ref{degmatter}).
\end{enumerate}
The square root of the logarithm is thus the only member of the family with a nondegenerate throat and finite matter. This explains why the function chosen in Ref.~\cite{Rueda} works, and it does so without computing $b(r)$ or the matter components. The result does not depend on the redshift function, provided that $\phi(r)$ is regular at the throat. Figure~\ref{zdergeneral} shows that the type of throat is not evident from the embedding diagram alone.

\subsection{The nondegenerate case $n=2$}

From now on $n=2$. Equation~(\ref{byz}) gives the shape function
\begin{equation}
b(r)=\frac{r\,C^2(br_0+2cr)^2}{C^2(br_0+2cr)^2+4r_0^8H^2\ln H}, \label{bdergeneral}
\end{equation}
which is considerably less simple than $z(r)$. The matter at the throat follows from Eq.~(\ref{eqfoc}) and the general relations~(\ref{limiteFOC}), (\ref{limitepl}) and~(\ref{limitepr}),
\begin{eqnarray}
\kappa\rho(r_0)&=&\frac{1}{r_0^2}\left[1-\frac{4r_0^4}{C^2(b+2c)}\right], \label{rho(r0)}\\
\kappa p_r(r_0)&=&-\frac{1}{r_0^2}, \label{pr(r0)}\\
\kappa p_t(r_0)&=&\frac{2r_0^2}{C^2(b+2c)}\left[1+r_0\phi'(r_0)\right]. \label{pl(r0)}
\end{eqnarray}
The energy density at the throat is positive for
\begin{equation}
C^2(b+2c)>4r_0^4, \label{phantom}
\end{equation}
and in that case $p_r(r_0)/\rho(r_0)<-1$, which corresponds to phantom matter~\cite{Lobo2005}. The constant $C$ plays the role of the factor $\lambda$ of Subsection~\ref{rescaling}. For any $b$ and $c$ satisfying~(\ref{cbpar}), a sufficiently large $C$ makes $\rho(r_0)$ positive.

The global properties also follow from $z(r)$.

\emph{Asymptotic behavior.} For $c>0$, and for $c=0$ with $b>0$, $z'\to0$ as $r\to\infty$ and the geometry is asymptotically flat if $\phi(r)$ tends to a constant. For $c<0$, $H$ returns to unity at $r_*=-r_0(1+b/c)>r_0$, where the two branches of $z(r)$ meet again. The areal radius is bounded by $r_*$, and the geometry is closed. The embedding surface is then a torus, with the throat at its inner equator and the sphere of maximal radius $r_*$ at its outer equator.

\emph{Sign of the energy density.} In the asymptotically flat cases $z$ grows only as $\sqrt{\ln r}$, more slowly than the Flamm paraboloid. By the criterion of Subsection~\ref{growth}, the energy density is necessarily negative in some region, for all values of $b$, $c$ and $C$ and for any redshift function, even when it is positive at the throat.

\emph{Null energy condition.} For $c\geq0$ one has $z''<0$ on the upper branch for all $r>r_0$. Indeed, $s=\sqrt{H-1}$ satisfies $2(s^2)''s^2-[(s^2)']^2=-(b+2c)^2/r_0^6<0$ and is therefore a concave increasing function of $r$, and $\sqrt{\ln(1+s^2)}$ is a concave increasing function of $s$. For $\phi=0$, Eq.~(\ref{necz}) then implies that $\rho+p_r<0$ in the whole space, and its integral over the equatorial surface has the value $-8\pi/\kappa$ of Eq.~(\ref{invariant}) for every member with $c\geq0$.

\subsection{Relation to the solution of Rueda et al.}\label{subsection comparison}

Rueda et al.~\cite{Rueda} prescribed the embedding function
\begin{equation}
\frac{z(r)}{r_0}=\sqrt{\ln\!\left[\tilde A+\left(\frac{\tilde Cr}{r_0}+\tilde D\right)^2\right]}, \label{zrueda}
\end{equation}
with $\tilde A=1-(\tilde C+\tilde D)^2$ fixed by the throat condition, and $\phi=0$. They restricted the parameters through the throat, flare-out and asymptotic flatness conditions, evaluated the total amount of exotic matter, and computed the quasinormal modes of scalar perturbations. Their function is Eq.~(\ref{zderfinal}) with
\begin{equation}
n=2, \quad C=r_0, \quad \frac{b}{r_0^2}=2\tilde C\tilde D, \quad \frac{c}{r_0^2}=\tilde C^2. \label{param_correspondence}
\end{equation}
Since $c=r_0^2\tilde C^2>0$, the closed geometries with $c<0$ and the asymptotically flat wormholes with $c=0$, $b>0$ are outside that parametrization, as are $\phi\neq0$ and $C\neq r_0$.

The expressions of the density and pressures are not given in Ref.~\cite{Rueda} because of their length. In terms of the embedding function they are short. With
\begin{equation}
q(r)=\tilde C\left(\frac{\tilde Cr}{r_0}+\tilde D\right), \qquad F(r)=q^2+H^2\ln H, \label{qF}
\end{equation}
one has $r_0H'=2q$ and $b/r=q^2/F$, and for $\phi=0$ the matter components are
\begin{eqnarray}
\kappa p_r&=&-\frac{q^2}{r^2F}, \label{prRueda}\\
\kappa p_t&=&\frac{qH\left[q^2(1+2\ln H)-\tilde C^2H\ln H\right]}{r\,r_0F^2}, \label{ptRueda}\\
\kappa\rho&=&-\kappa p_r-2\kappa p_t. \label{rhoRuedaall}
\end{eqnarray}
The last relation holds for any wormhole with $\phi=0$, because in that case the component $R_{tt}$ of the Ricci tensor vanishes. At the throat, where $\ln H=0$, these expressions reduce to
\begin{eqnarray}
\kappa\rho(r_0)&=&\frac{1}{r_0^2}\left[1-\frac{2}{\tilde C(\tilde C+\tilde D)}\right], \label{rhoRueda}\\
\kappa p_r(r_0)&=&-\frac{1}{r_0^2}, \label{prRuedath}\\
\kappa p_t(r_0)&=&\frac{1}{r_0^2\,\tilde C(\tilde C+\tilde D)}, \label{ptRuedath}
\end{eqnarray}
in agreement with Eqs.~(\ref{rho(r0)})--(\ref{pl(r0)}). The radial pressure is negative in the whole space. The tangential pressure is positive in the whole space, because $2p_t=-(\rho+p_r)$ and $\rho+p_r<0$ for this family. Only the energy density can change sign. From Eq.~(\ref{rhoRueda}) it follows that $\rho(r_0)>0$ if and only if $\tilde C(\tilde C+\tilde D)>2$. Table~\ref{tab:rueda} applies this condition to the parameter values considered in that work.

\begin{table}[h]
\centering
\caption{Sign of the energy density at the throat of the wormholes of Ref.~\cite{Rueda}, from Eq.~(\ref{rhoRueda}), for the values of $\tilde C$ considered there and $0.2\leq\tilde D\leq2$.}
\label{tab:rueda}
\begin{tabular}{cc}
\hline\hline
$\tilde C$ & $\rho(r_0)>0$ \\
\hline
$0.4$ & never \\
$0.8$ & for $\tilde D>1.70$ \\
$1.2$ & for $\tilde D>0.47$ \\
$1.6$ & always \\
\hline\hline
\end{tabular}
\end{table}

\begin{figure*}[t]
\centering
\includegraphics[width=0.95\textwidth]{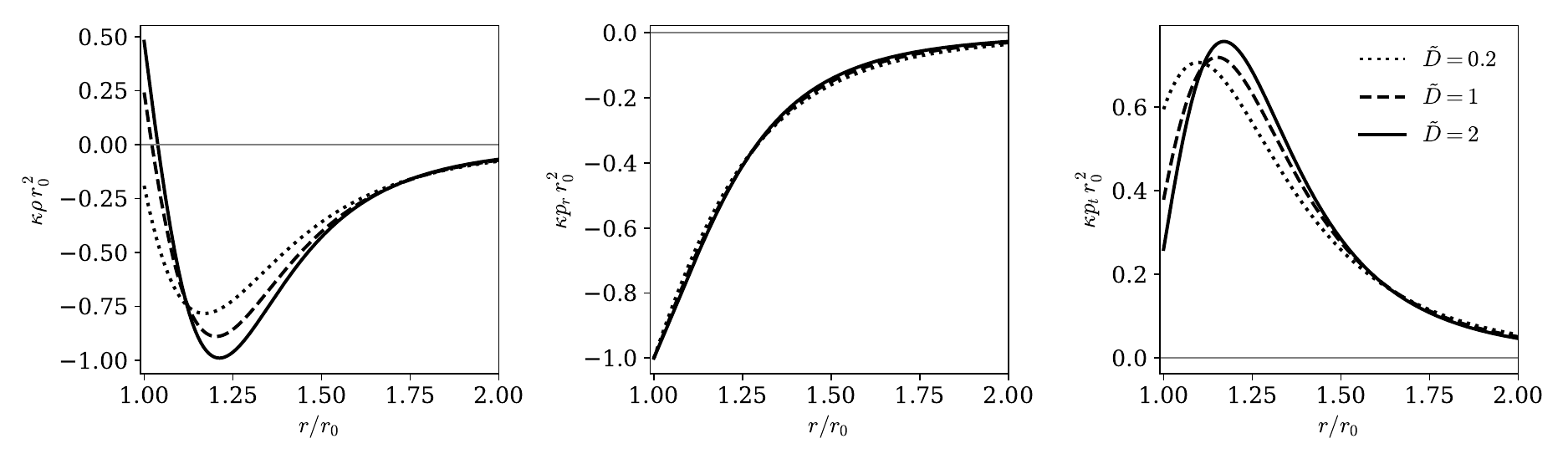}
\caption{Energy density (left), radial pressure (center) and tangential pressure (right) of the wormholes of Ref.~\cite{Rueda} for $\tilde C=1.2$ and three values of $\tilde D$, from Eqs.~(\ref{prRueda})--(\ref{rhoRuedaall}). For $\tilde D=1$ and $\tilde D=2$ the density is positive at the throat and changes sign at $r\approx1.022\,r_0$ and $r\approx1.039\,r_0$, respectively. The pressures do not change sign.}
\label{fig:density}
\end{figure*}

Where $\rho(r_0)$ is positive, the region of positive density is thin. Figure~\ref{fig:density} shows the density and the pressures for three examples with $\tilde C=1.2$. Within the parameter ranges of Table~\ref{tab:rueda}, the density becomes negative before $r=1.05\,r_0$, in agreement with the general result that it cannot be nonnegative everywhere.

The scalar quasinormal modes computed in Ref.~\cite{Rueda} have negative imaginary parts, which indicates stability, except in a small interval of $\tilde D$ for $\tilde C=0.4$ and the third overtone, where the authors question the accuracy of the approximation. The stability of the remaining members of the family is an open problem.

\section{Application II: Two and three throats}\label{SectionTT}

The second application is the two-throat wormhole of Ref.~\cite{TwoThroats}, obtained by prescribing
\begin{equation}
r(z)=r_0+K(z^2-a)^2, \qquad K>0,\; a>0. \label{rtt}
\end{equation}
This solution describes a static and spherically symmetric wormhole with two identical throats of radius $r_0$, located symmetrically at $z=\pm\sqrt a$. Between them there is an intermediate region whose areal radius grows up to a maximum value at $z=0$, and beyond each throat the space opens toward an asymptotically flat region. The parameter $a$ fixes the separation of the throats, and $K$ controls how fast the surface opens. A traveler going from one asymptotic region to the other crosses the two throats in succession.

The solution shows the main advantage of  the profile $r(z)$ introduced in Subsection~\ref{inverse}, since a geometry with several throats is described by a single polynomial. Here we take $\phi=0$, except where stated, and use the criteria of Subsection~\ref{criteria} to obtain further properties of this solution.

\subsection{Geometry from a single function}

The derivatives of the profile are
\begin{equation}
\dot r=4Kz(z^2-a), \qquad \ddot r=4K(3z^2-a). \label{dertt}
\end{equation}
There are three spheres with $\dot r=0$. The spheres at $z=\pm\sqrt a$, where $\ddot r=8Ka>0$, are two nondegenerate throats of radius $r_0$. The sphere at $z=0$, where $\ddot r=-4Ka<0$, is an anti-throat of radius
\begin{equation}
r_*=r_0+Ka^2. \label{rstar}
\end{equation}
Since $|\dot r|\to\infty$ as $z\to\pm\infty$, the two exterior regions are asymptotically flat.

In terms of $r$ the same geometry requires four branches of $z(r)$ and two shape functions,
\begin{equation}
b_\pm(r)=\frac{r}{1+16K(r-r_0)\left[a\pm\sqrt{(r-r_0)/K}\,\right]}, \label{btt}
\end{equation}
where $b_+$ holds for $r\geq r_0$ in the exterior regions and $b_-$ holds for $r_0\leq r\leq r_*$ between the throats. The function $r(z)$ covers all these regions and is smooth across the throats and the anti-throat.

\subsection{Matter content}

Equation~(\ref{rhoz}) gives the energy density in closed form,
\begin{equation}
\kappa\rho=\frac{1-8Kr_0(3z^2-a)-8K^2(z^2-a)^3}{r^2P^2}, \label{rhott}
\end{equation}
and Eqs.~(\ref{prz}) and~(\ref{ptz}) give the pressures,
\begin{equation}
\kappa p_r=-\frac{1}{r^2P}, \qquad \kappa p_t=\frac{4K(3z^2-a)}{rP^2}. \label{ptt}
\end{equation}
The radial pressure is negative everywhere. The tangential pressure is negative for $|z|<\sqrt{a/3}$ and positive outside. At the throats $\kappa p_r=-1/r_0^2$, $\kappa p_t=8Ka/r_0$ and
\begin{equation}
\kappa\rho(r_0)=\frac{1-16Kar_0}{r_0^2}, \label{rhothroat}
\end{equation}
which is positive for $a<1/(16Kr_0)$, as found in Ref.~\cite{TwoThroats}. The numerator of Eq.~(\ref{rhott}) is a decreasing function of $z^2$ that tends to $-\infty$, and it is positive at $z=0$. The density therefore changes sign exactly once on each side. If $a<1/(16Kr_0)$, it is positive in the whole region between the throats, including both of them, and becomes negative only in the exterior regions. That it must be negative somewhere was to be expected from Subsection~\ref{growth}, because $z$ grows as $r^{1/4}$, more slowly than the Flamm paraboloid.

\begin{figure}[h]
\centering
\includegraphics[width=0.42\textwidth]{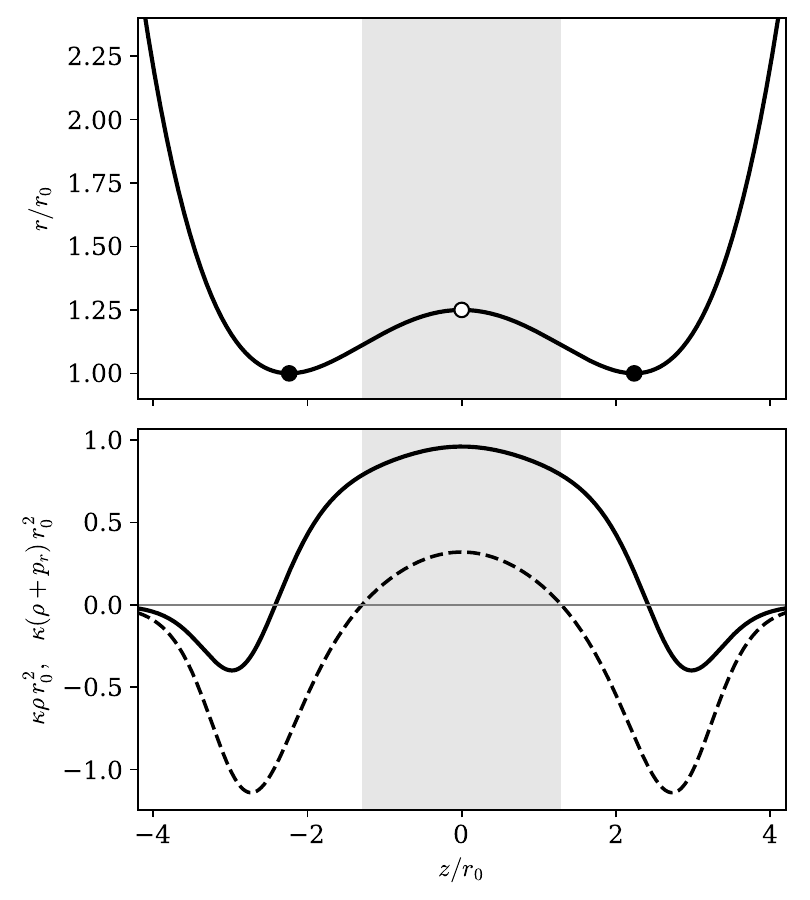}
\caption{Two-throat wormhole~(\ref{rtt}) with $K=0.01/r_0^3$, $a=5r_0^2$ and $\phi=0$. The top panel shows the profile $r(z)$, with the throats (filled circles) and the anti-throat (open circle). The bottom panel shows $\kappa\rho\,r_0^2$ (solid line) and $\kappa(\rho+p_r)\,r_0^2$ (dashed line). All the energy conditions hold in the shaded region $|z|\leq\sqrt{a/3}$. The density is positive between the throats and becomes negative outside them.}
\label{fig:tt}
\end{figure}

\emph{Energy conditions.} By Eq.~(\ref{necz}), the radial null energy condition holds where $\ddot r\leq0$, that is, for
\begin{equation}
|z|\leq\sqrt{a/3}. \label{necregion}
\end{equation}
In this region the weak, dominant and strong energy conditions are also satisfied, since Eqs.~(\ref{rhoz})--(\ref{ptz}) with $\phi=0$ and $\ddot r\leq0$ give $\rho\geq|p_r|$, $\rho\geq|p_t|$ and $\rho+p_r+2p_t=0$. The violation is thus confined to $|z|>\sqrt{a/3}$. This makes precise the statement of Ref.~\cite{TwoThroats} that the energy conditions are violated throughout the spacetime, which holds at the throats and in the exterior regions but not around the anti-throat. That a nondegenerate anti-throat satisfies all the pointwise energy conditions when $\phi=0$ was shown in general in Ref.~\cite{LoboN}. Figure~\ref{fig:tt} shows the profile and the matter content for an example with $\rho(r_0)>0$.

\subsection{Stretching and throat separation}

Under the rescaling $z\to\lambda z$ of Subsection~\ref{rescaling}, the profile keeps its form with
\begin{equation}
a\to\lambda^2a, \qquad K\to K/\lambda^4. \label{ttscaling}
\end{equation}
The radii $r_0$ and $r_*$ do not change, because $Ka^2$ is invariant. The separation of the throats along $z$, $2\sqrt a$, is multiplied by $\lambda$, while the product $Ka$ that controls the matter at the throats is divided by $\lambda^2$. Hence, for any given radii of the throats and of the anti-throat, the density at the throats is positive if the separation is large enough. In terms of $r_*$ the condition $a<1/(16Kr_0)$ becomes
\begin{equation}
2\sqrt a>8\sqrt{r_0(r_*-r_0)}. \label{ttsep}
\end{equation}
In Ref.~\cite{TwoThroats} the sign of the density was discussed at fixed $K$, where it is positive only for sufficiently close throats, and it was noted that a smaller $K$ allows larger separations. At fixed radii the condition is reversed, and the density is positive only for sufficiently distant throats. Both statements follow from Eq.~(\ref{rhothroat}). Thus the throats can be far apart and the region between them can be much wider than the throats, with a positive density at both. For example, $K=0.0016/r_0^3$ and $a=25r_0^2$ give a separation $2\sqrt a=10r_0$, an anti-throat of radius $r_*=2r_0$, and $\kappa\rho(r_0)=0.36/r_0^2$.

\subsection{Integrated violation of the null energy condition}

For $\phi=0$ the region between the throats gives no net contribution,
\begin{equation}
\int_{|z|<\sqrt a}(\rho+p_r)\,dA=0, \label{ttzero}
\end{equation}
the positive part from $|z|<\sqrt{a/3}$ compensating the negative one near the throats. This cancellation is specific to the area element of the equatorial surface. With the proper radial distance as measure, the integral of $\rho+p_r$ is negative in every region between a throat and the neighboring anti-throat~\cite{LoboN}.

\subsection{More throats}

Lobo et al.~\cite{LoboN} constructed wormholes with any number of throats and $\phi=0$ by prescribing $dr/dl$, the derivative of the areal radius with respect to the proper radial distance. The profile $r(z)$ allows a similar extension. For $N$ different values $z_i$ placed symmetrically about $z=0$,
\begin{equation}
r(z)=r_0+K\prod_{i=1}^{N}(z-z_i)^2 \label{Nthroats}
\end{equation}
has $N$ nondegenerate throats of radius $r_0$ at $z=z_i$ and one anti-throat between each pair of consecutive throats, and it is asymptotically flat. For odd $N$ there is a throat at $z=0$, and for even $N$ there is an anti-throat. The function $z(r)$ has $2N$ branches, while $r(z)$ is always a single polynomial of degree $2N$, so  the advantage of the profile $r(z)$ increases with the number of throats. In the two exterior regions, where $r\to\infty$, $z$ grows only as $r^{1/(2N)}$. By the criterion of Subsection~\ref{growth}, the energy density is therefore negative somewhere in each of these regions for any $N\geq2$. This argument does not restrict the density between two consecutive throats, where $r$ cannot exceed the radius of the anti-throat located between them. Equation~(\ref{Nthroats}) is a generalization of the profile~(\ref{rtt}) used in Ref.~\cite{TwoThroats}, which is recovered for $N=2$ with $z_1=-\sqrt a$ and $z_2=\sqrt a$. The two constructions are complementary. The construction of Ref.~\cite{LoboN} gives the geometry directly in terms of the proper distance, and also applies when the spatial section cannot be embedded in Euclidean space. The profile $r(z)$ gives the embedding surface and $g_{zz}$ as algebraic functions. Other two-throat solutions with $\phi\neq0$ or with additional sources are given in Refs.~\cite{Pradhan2026,Amaral2026}.

\subsection{Three symmetric throats}\label{three}

\begin{figure*}[t]
\centering
\includegraphics[width=0.85\textwidth]{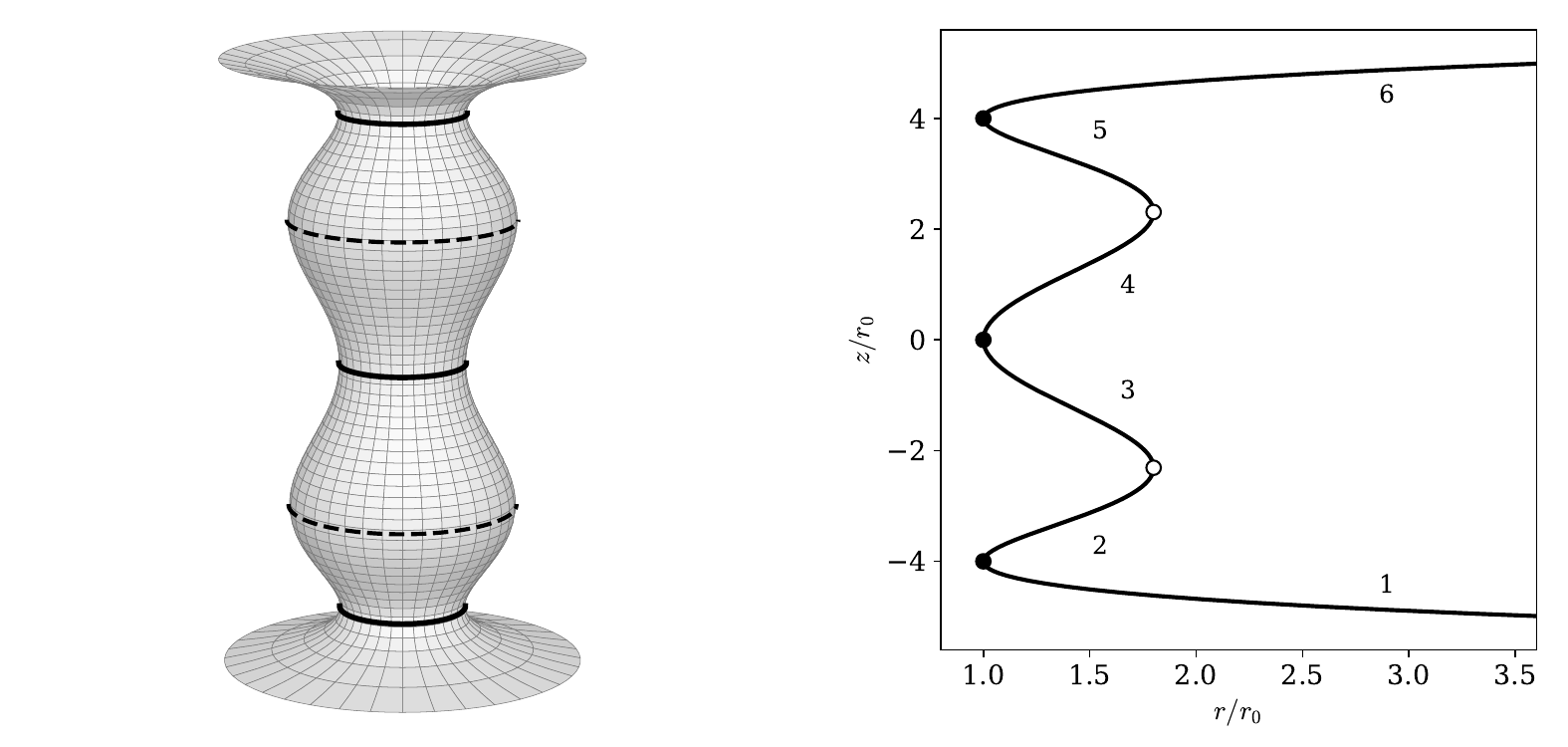}
\caption{Wormhole with three throats, Eq.~(\ref{threethroats}), with $d=4r_0$ and $K$ chosen so that the anti-throats have radius $1.8\,r_0$. The left panel shows the embedding surface, with the throats (solid lines) and the anti-throats (dashed lines). The right panel shows the same surface as $z(r)$, with the throats (filled circles), the anti-throats (open circles) and the six branches numbered.}
\label{fig:three}
\end{figure*}

The number of throats and their positions in Eq.~(\ref{Nthroats}) are free parameters, and each choice gives a different wormhole. The choice made here is arbitrary and only plays the role of an example of application of the method. We consider three equally spaced throats, placed symmetrically about $z=0$. This is the simplest case beyond two throats, and it introduces a single new length, the distance $d$ between consecutive throats. Setting $N=3$, $z_1=-d$, $z_2=0$ and $z_3=d$ in Eq.~(\ref{Nthroats}), we obtain
\begin{equation}
r(z)=r_0+Kz^2(z^2-d^2)^2. \label{threethroats}
\end{equation}
The derivatives are
\begin{eqnarray}
\dot r&=&2Kz(z^2-d^2)(3z^2-d^2), \label{d1three}\\
\ddot r&=&2K(15z^4-12d^2z^2+d^4). \label{d2three}
\end{eqnarray}
Besides the three throats, $\dot r$ vanishes at $z=\pm d/\sqrt3$, where there are two anti-throats of radius
\begin{equation}
r_*=r_0+\frac{4}{27}Kd^6. \label{rstar3}
\end{equation}
A traveler who enters from one of the two asymptotically flat regions crosses a first throat, an intermediate region of finite size, the central throat, a second intermediate region and the third throat before reaching the other asymptotically flat region. Figure~\ref{fig:three} shows the embedding surface, which is given directly by Eq.~(\ref{threethroats}). In terms of $z(r)$ the same surface requires six branches, which are the solutions of a cubic equation. The matter components follow from Eqs.~(\ref{rhoz})--(\ref{ptz}) with the derivatives above. In what follows $\phi=0$.

\emph{Energy conditions.} As in the case of two throats, all the pointwise energy conditions hold where $\ddot r\leq0$. From Eq.~(\ref{d2three}) this occurs for
\begin{equation}
\frac{6-\sqrt{21}}{15}\leq\frac{z^2}{d^2}\leq\frac{6+\sqrt{21}}{15}, \label{nec3}
\end{equation}
that is, for $0.307\,d\leq|z|\leq0.840\,d$. There are thus two separate regions without exotic matter, one around each anti-throat, and the exotic matter is located around the three throats and in the exterior regions.

\emph{Energy density.} The density is positive at the three throats if $K<1/(16r_0d^4)$. Under the rescaling of Subsection~\ref{rescaling} one has $d\to\lambda d$ and $K\to K/\lambda^6$, so that $r_0$ and $r_*$ do not change. In terms of these radii the condition becomes
\begin{equation}
d>6\sqrt{3}\,\sqrt{r_0(r_*-r_0)} , \label{sep3}
\end{equation}
and it can always be satisfied by separating the throats. For instance, for $r_*=1.8\,r_0$ the distance between consecutive throats must satisfy $d>9.3\,r_0$. The density is always negative somewhere in the exterior regions, because there $z$ grows only as $r^{1/6}$.

\subsection{Merging of the throats}

When the throats approach each other, they can merge into one. In the case of two throats, as $a\to0$ the two throats and the anti-throat merge at $z=0$ and the profile becomes $r=r_0+Kz^4$. The second derivative $\ddot r$ vanishes there, so the result is a single degenerate throat. The saturation $\rho+p_r=0$ of Eq.~(\ref{degmatter}) is then easy to understand, because two spheres at which the null energy condition is violated merge with one at which it is satisfied. The limiting geometry is still a traversable wormhole. The areal radius has a minimum at $z=0$, there are no horizons, the curvature is finite, and both sides are asymptotically flat. The null energy condition is violated on both sides of the throat, but not at the throat itself. The same occurs for three throats. As $d\to0$ the three throats and the two anti-throats merge at $z=0$ and Eq.~(\ref{threethroats}) becomes $r=r_0+Kz^6$, with a degenerate throat that is even flatter, in the sense that near $z=0$ the areal radius grows as $z^6$ instead of $z^4$. The space around the throat is then even closer to a cylinder of radius $r_0$. The exponent of $z$ is twice the number of throats that have merged. The saturation at the throat does not remove the need for exotic matter. If $\rho+p_r\geq0$ held everywhere, the areal radius could not increase away from the throat.

\section{Application III: Power-law profiles}\label{SectionPL}

The last application is the family
\begin{equation}
r(z)=r_0+K|z|^{2m}, \qquad K>0, \label{rpl}
\end{equation}
which depends on a single exponent $m$. For integer $m$ it is the result of merging $m$ throats, as shown in the previous section, and $m=1$ is the case $N=1$ of Eq.~(\ref{Nthroats}). Here $m$ can take any value that gives a wormhole. The family is simple enough to carry out the complete analysis, and it contains wormholes whose energy density is positive in the whole space. We take $\phi=0$.

\subsection{Geometry}

In this case both generating functions are elementary,
\begin{equation}
z(r)=\pm\left(\frac{r-r_0}{K}\right)^{\frac{1}{2m}}, \label{zpl}
\end{equation}
and the shape function is
\begin{equation}
b(r)=\frac{r}{1+4m^2K^{1/m}(r-r_0)^{2-1/m}}. \label{bpl}
\end{equation}
The throat condition~(\ref{limitdez(r)}) and the asymptotic flatness condition~(\ref{asint plana}) both require $m>1/2$. For $m=1/2$ the surface is a cone on each side, with an edge at $z=0$. At large $r$,
\begin{equation}
b(r)\simeq\frac{r^{1/m-1}}{4m^2K^{1/m}}, \label{bplinf}
\end{equation}
so that $b$ diverges for $1/2<m<1$, tends to the constant $1/(4K)$ for $m=1$, and tends to zero for $m>1$.

\subsection{Types of throat}

The second derivative of the profile is
\begin{equation}
\ddot r=2m(2m-1)K|z|^{2m-2}, \label{d2pl}
\end{equation}
and its value at $z=0$ gives the type of throat directly, as summarized in Table~\ref{tab:pl}. The three types of Table~\ref{tab:throats} appear, and only $m=1$ gives a nondegenerate throat with finite matter. This classification is not specific to power-law profiles, because the type of throat depends only on the behavior of $r(z)$ near $z=0$. If $r-r_0\propto|z|^p$ there, the throat is singular for $1<p<2$, nondegenerate for $p=2$, and degenerate for $p>2$. The logarithmic family of Sec.~\ref{SectionIII} has $p=n$, which explains why the same three types were found there.

\begin{table}[h]
\centering
\caption{Properties of the power-law profiles~(\ref{rpl}). The last column gives the limit of $b(r)$ as $r\to\infty$.}
\label{tab:pl}
\begin{tabular}{cccc}
\hline\hline
$m$ & $\ddot r(0)$ & Throat & $b(\infty)$ \\
\hline
$1/2<m<1$ & $\infty$ & singular & $\infty$ \\
$m=1$ & $2K$ & nondegenerate & $1/(4K)$ \\
$m>1$ & $0$ & degenerate & $0$ \\
\hline\hline
\end{tabular}
\end{table}

\subsection{Matter content}

\begin{figure*}[t]
\centering
\includegraphics[width=0.8\textwidth]{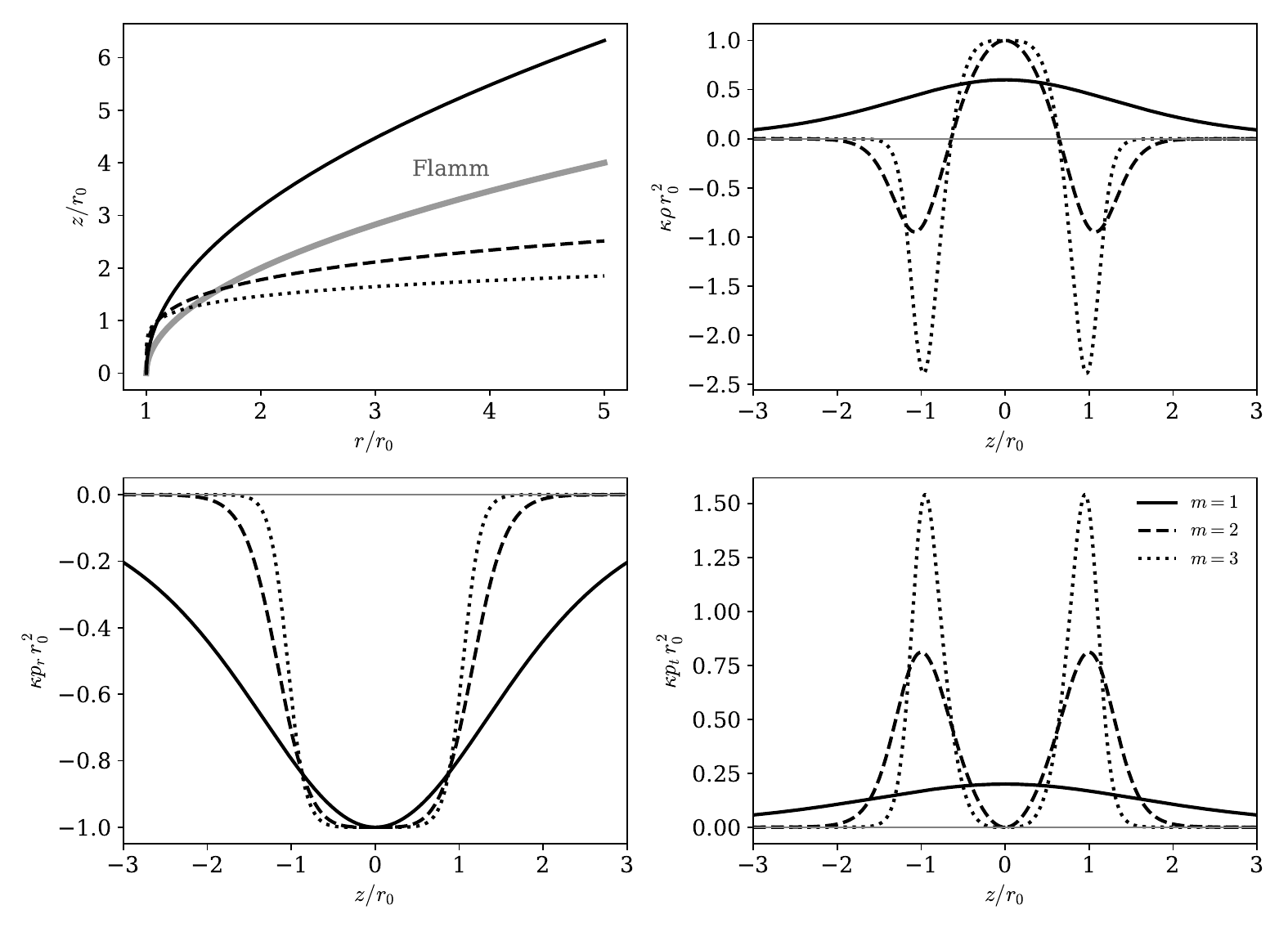}
\caption{Power-law wormholes~(\ref{rpl}) with $Kr_0^{2m-1}=0.1$ for $m=1$ (solid lines), $m=2$ (dashed lines) and $m=3$ (dotted lines). The panels show the embedding function $z(r)$, the energy density, the radial pressure and the tangential pressure. The gray line in the first panel is the Flamm paraboloid. Only for $m=1$ is the surface never below it, and only in that case is the density positive everywhere.}
\label{fig:pl}
\end{figure*}

With $P=1+4m^2K^2|z|^{4m-2}$, Eqs.~(\ref{rhoz})--(\ref{ptz}) give
\begin{eqnarray}
\kappa p_r&=&-\frac{1}{r^2P}, \label{prpl}\\
\kappa p_t&=&\frac{2m(2m-1)K|z|^{2m-2}}{rP^2}, \label{ptpl}
\end{eqnarray}
and $\kappa\rho=-\kappa p_r-2\kappa p_t$, which can be written as
\begin{eqnarray}
\kappa\rho&=&\frac{1}{r^2P^2}\Big[1-4m(2m-1)Kr_0|z|^{2m-2} \nonumber \\
&&-4m(m-1)K^2|z|^{4m-2}\Big]. \label{rhopl}
\end{eqnarray}
The radial pressure is negative and the tangential pressure is positive. Since $\ddot r>0$ for $z\neq0$, the radial null energy condition is violated everywhere, except at the throat itself when $m>1$. The integral~(\ref{invariant}) equals $-8\pi/\kappa$ for every $m>1/2$. The exponent changes the location of the exotic matter but not the value of this integral. The results for $m=1$, $2$ and $3$ are compared in Fig.~\ref{fig:pl}.

\subsection{The case $m=1$ and positive energy density everywhere}

For $m=1$ the embedding surface is a paraboloid and the shape function is
\begin{equation}
b(r)=\frac{r}{1+4K(r-r_0)}. \label{b1}
\end{equation}
Equation~(\ref{rhopl}) reduces to
\begin{equation}
\kappa\rho=\frac{1-4Kr_0}{r^2\left[1+4K(r-r_0)\right]^2}, \label{rho1}
\end{equation}
so that the sign of the energy density is the same in the whole space, and it is positive for
\begin{equation}
4Kr_0<1. \label{pos1}
\end{equation}
This case illustrates the criterion of Subsection~\ref{growth}. The embedding function $|z|=\sqrt{(r-r_0)/K}$ lies above the Flamm paraboloid $2\sqrt{r_0(r-r_0)}$ exactly when $4Kr_0<1$. The condition~(\ref{flammbound}), which is only necessary in general, is here also sufficient. The wormholes of Secs.~\ref{SectionIII} and~\ref{SectionTT} cannot satisfy this bound, because their embedding functions grow more slowly than $\sqrt r$. The construction of Subsection~\ref{phantomsec} gives the same result, because $2r\ddot r-\dot r^{\,2}=4Kr_0$ is constant.

The remaining combinations are
\begin{eqnarray}
\kappa(\rho+p_r)&=&-\frac{4K}{rP^2}, \label{nec1}\\
\kappa(\rho+p_t)&=&\frac{1-4Kr_0+2Kr}{r^2P^2}, \label{nect1}
\end{eqnarray}
with $P=1+4K(r-r_0)$. The second one is positive everywhere for $2Kr_0<1$. The matter is still exotic, because the radial null energy condition is violated at every point. For $4Kr_0<1$ the equation-of-state parameter is
\begin{equation}
\frac{p_r}{\rho}=-\frac{1+4K(r-r_0)}{1-4Kr_0}<-1, \label{w1}
\end{equation}
so the matter is of phantom type in the whole space, and not only at the throat.

In the limiting case $4Kr_0=1$ one obtains $b=r_0$ and $\rho=0$, and the spatial section is that of the Schwarzschild geometry. The spacetime is not the Schwarzschild one, since $\phi=0$ and there is no horizon. It is the spatial-Schwarzschild wormhole~\cite{Dadhich2002}, supported only by the pressures $\kappa p_r=-r_0/r^3$ and $\kappa p_t=r_0/(2r^3)$. The family~(\ref{b1}) extends it to wormholes with energy density of either sign.

\subsection{The case $m>1$ and the advantage of the embedding function}

For $m>1$ the throat is degenerate, with the matter content~(\ref{degmatter}). The bracket in Eq.~(\ref{rhopl}) equals one at $z=0$ and decreases monotonically to $-\infty$, so the density is positive near the throat and changes sign once on each side, for every value of $K$. This agrees with the criterion of Subsection~\ref{growth}, because $z$ grows as $r^{1/(2m)}$. The tangential null energy condition is satisfied in the whole space if
\begin{equation}
Kr_0^{2m-1}\leq\frac{1}{(2m^2)^m\,(m-1)^{m-1}}, \label{boundpl}
\end{equation}
which gives $Kr_0^3\leq1/64$ for $m=2$.

This case shows clearly why the embedding function can be preferable to the shape function. Near the throat, Eq.~(\ref{bpl}) gives
\begin{equation}
b(r)\simeq r-4m^2K^{1/m}r_0(r-r_0)^{2-1/m}, \label{bnear}
\end{equation}
whose second derivative diverges at $r=r_0$ for every $m>1$. An analysis based only on $b(r)$ might suggest a singular throat. However, for integer $m$ the profile $r(z)$ is a polynomial, the metric~(\ref{metricz}) is smooth at $z=0$, and the curvature is finite. The divergence is due only to the use of $r$ as a coordinate.

Finally, if $K=r_0/L^{2m}$ with $L$ fixed, the profile $r=r_0[1+(z/L)^{2m}]$ tends for $m\to\infty$ to a cylinder of radius $r_0$ and length $2L$ joined at its ends to two planes. The violation of the null energy condition is then concentrated in two thin rings at $|z|\simeq L$, while the integral~(\ref{invariant}) keeps its value.

\section{Conclusions}\label{SectionV}

We have developed a method to construct static, spherically symmetric traversable wormholes in which the embedding function $z(r)$, instead of the shape function $b(r)$, is the generating function. The Morris--Thorne constraints were translated into conditions on $z(r)$, as summarized in Table~\ref{tab:constraints}, and general criteria were derived that hold for any embedding function.

The use of $z(r)$, or of its inverse $r(z)$, as the generating function has the following advantages.
\begin{enumerate}[(i)]
\item \emph{The embedding is guaranteed.} The surface is prescribed from the outset and is complete in $\mathbb{R}^3$, with all its throats and asymptotic regions. The condition $b(r)/r\leq1$ holds automatically.
\item \emph{Only derivatives are needed.} The shape function and the matter components follow from $z(r)$ by differentiation, whereas obtaining $z(r)$ from $b(r)$ requires an integral that often has no closed form.
\item \emph{The type of throat is read directly.} The ratio $z''/z'^3$ at the throat tells whether the throat is nondegenerate, degenerate or singular, and whether the matter is finite there, before computing the matter components.
\item \emph{The exotic matter is located by inspection.} At throats and anti-throats the sign of $\ddot r$ decides whether the radial null energy condition is violated, for any regular $\phi$. For $\phi=0$ this holds at every point, and all the energy conditions are satisfied where $\ddot r\leq0$.
\item \emph{The sign of the energy density is constrained globally.} The density can be nonnegative everywhere only if the embedding surface nowhere lies below the Flamm paraboloid with the same throat radius, $|z(r)-z(r_0)|=2\sqrt{r_0(r-r_0)}$. This excludes every function that grows more slowly than $\sqrt r$, for any redshift function. The pointwise condition $\ddot r<(1+\dot r^{\,2})/(2r)$ is equivalent to $\rho>0$.
\item \emph{Several throats are described by one function.} The profile $r(z)$ is single-valued and smooth across throats and anti-throats, where $z(r)$ and $b(r)$ need several branches. With $z$ as the radial coordinate, the single metric~(\ref{metricz}) covers the whole wormhole and is regular at the throats and anti-throats, where $g_{rr}$ diverges. It is also regular at degenerate throats, where the derivatives of $b(r)$ can diverge.
\item \emph{Each solution generates a family.} The rescaling $z\to\lambda z$ preserves the radii of the throats and anti-throats, and for $\lambda$ large enough it makes the energy density positive at any nondegenerate throat. If $\phi=0$, $\ddot r>0$ and $2r\ddot r-\dot r^{\,2}$ is bounded above, it gives wormholes supported by phantom matter in the whole space.
\end{enumerate}

The integral of $\rho+p_r$ over the embedding surface weighted with $e^{-\phi}$, $\int(\rho+p_r)\,e^{-\phi}\,dA$, is negative and depends only on the asymptotic values of $\phi$. It equals $-8\pi/\kappa$ if $\phi$ tends to zero on the two sides. No regular redshift function can therefore remove the exotic matter, whatever the number of throats.

The method also has a limitation. If $b(r)$ becomes negative beyond some radius, as for an asymptotically anti-de Sitter exterior or an exterior of negative mass, the embedding function describes only the region with $b\geq0$, which contains the throats, and the value of the integral given above does not apply.

The method was applied to three families of wormholes.

The logarithmic family~(\ref{zderfinal}) shows how the exponent $n$ selects the type of throat. The throat is singular for $1<n<2$, nondegenerate for $n=2$ and degenerate for $n>2$. The case $n=2$ contains the wormhole of Rueda et al.~\cite{Rueda}, for which we gave the energy density and the pressures in closed form and showed for which parameters the density at the throat is positive. The family also includes closed geometries ($c<0$), an additional asymptotically flat case ($c=0$, $b>0$) and arbitrary regular redshift functions.

The second family consists of wormholes with two and three symmetric throats, each described by a single polynomial. For $\phi=0$ they satisfy all the pointwise energy conditions around the anti-throats. For given radii of the throats and anti-throats, the energy density is positive at all the throats if they are sufficiently separated. When the throats merge, the result is a single degenerate throat, which is still traversable.

The third family, the power-law profiles, shows that the type of throat depends only on the behavior of the profile near it. It contains a simple wormhole, the paraboloid with $4Kr_0<1$, whose energy density is positive in the whole space. The null energy condition is nevertheless violated, as in all the solutions considered here.

The central contribution of this paper is the method, and the solutions presented are examples of its application. Their stability was not analyzed, because it depends on the specific solution under consideration and must be studied in each case.

A natural extension is to consider modified theories of gravity. Two classes of results must be distinguished. The conditions that follow only from the embedding and from the metric~(\ref{MMTZ}), which are the throat and flare-out conditions, the condition $b/r\leq1$ and asymptotic flatness (rows 1--4 of Table~\ref{tab:constraints}), hold in any metric theory. The same is true of the finiteness of the curvature at the throat. The relations between the geometry and the matter (rows 5--7 of Table~\ref{tab:constraints} and the criteria on the energy density and the energy conditions) use the Einstein equations. In a theory with field equations of the form $G_{\mu\nu}+\mathcal{H}_{\mu\nu}=\kappa T_{\mu\nu}$ they must be derived again, with $\mathcal{H}_{\mu\nu}$ written in terms of $z(r)$ and $\phi(r)$~\cite{Godani,Sadeghi,Archana}.

\begin{acknowledgements}
This work was supported by the Dirección de Investigación y Creación Artística at the Universidad del Bío-Bío through grants No. RE2320220 and GI2310339.
\end{acknowledgements}

\noindent\textbf{Data Availability Statement} This manuscript has no associated data. [Authors' comment: Data sharing not applicable to this article as no datasets were generated or analysed during the current study.]

\noindent\textbf{Code Availability Statement} This manuscript has no associated code/\allowbreak software. [Authors' comment: Code/\allowbreak Software sharing not applicable to this article as no code/\allowbreak software was generated or analysed during the current study.]

\appendix

\section{Algebraic derivation of \texorpdfstring{$G_{\mu\nu}$}{Gμν} in terms of \texorpdfstring{$z,\phi$}{z,Φ}}
\label{app:Einstein_derivation}

For metric~(\ref{MMT}) the Einstein equations in terms of $b(r)$ and $\phi(r)$ are~\cite{Morris 1,Visser}
\begin{eqnarray}
\kappa \rho &=& \frac{b'}{r^2}, \label{EE_rho_b} \\
\kappa p_r &=& -\frac{b}{r^3} + 2\left(1 - \frac{b}{r}\right)\frac{\phi'}{r}, \label{EE_pr_b} \\
\kappa p_t &=& \left(1 - \frac{b}{r}\right)\left[\phi'' + \phi'^2 + \frac{\phi'}{r}\right. \nonumber \\
&& \left. - \frac{b'r - b}{2r(r-b)}\left(\phi' + \frac{1}{r}\right)\right]. \label{EE_pt_b}
\end{eqnarray}
The embedding relation~(\ref{byz}) and its derivative give
\begin{eqnarray}
1-\frac{b}{r}&=&\frac{1}{1+z'^2}, \label{1-b/r_app}\\
b'&=&\frac{z'\left(z'^3+2rz''+z'\right)}{(1+z'^2)^2}, \label{bprime_z_final}\\
\frac{b'r-b}{2r(r-b)}&=&\frac{z'z''}{1+z'^2}. \label{final_combination}
\end{eqnarray}
Equation~(\ref{EA}) follows from Eqs.~(\ref{EE_rho_b}) and~(\ref{bprime_z_final}), Eq.~(\ref{EB}) from Eqs.~(\ref{EE_pr_b}) and~(\ref{1-b/r_app}), and Eq.~(\ref{EC}) from Eqs.~(\ref{EE_pt_b}), (\ref{1-b/r_app}) and~(\ref{final_combination}).

The equations in terms of $r(z)$ follow from the change of variable
\begin{eqnarray}
z'&=&\frac{1}{\dot r}, \qquad z''=-\frac{\ddot r}{\dot r^{\,3}}, \qquad 1+z'^2=\frac{P}{\dot r^{\,2}}, \label{change1}\\
\phi'&=&\frac{\dot\phi}{\dot r}, \qquad \phi''=\frac{1}{\dot r^{\,2}}\left(\ddot\phi-\frac{\ddot r}{\dot r}\,\dot\phi\right), \label{change2}
\end{eqnarray}
where a dot denotes $d/dz$ and $P=1+\dot r^{\,2}$. Substituting these relations into Eqs.~(\ref{EA})--(\ref{EC}), we obtain Eqs.~(\ref{rhoz})--(\ref{ptz}). All the terms with $\dot r$ in the denominator cancel, so the resulting equations are regular at the throats and anti-throats, where $\dot r=0$.

\section{Curvature and regularity}\label{app:curvature}

In an orthonormal frame, the independent nonzero components of the Riemann tensor of metric~(\ref{metricz}) are
\begin{eqnarray}
R_{\hat t\hat z\hat t\hat z}&=&\frac{\ddot\phi+\dot\phi^2}{P}-\frac{\dot r\ddot r\dot\phi}{P^2}, \label{Rtz}\\
R_{\hat t\hat \theta\hat t\hat \theta}&=&\frac{\dot r\dot\phi}{rP}, \label{Rtth}\\
R_{\hat z\hat \theta\hat z\hat \theta}&=&-\frac{\ddot r}{rP^2}, \label{Rzth}\\
R_{\hat \theta\hat \varphi\hat \theta\hat \varphi}&=&\frac{1}{r^2P}, \label{Rthph}
\end{eqnarray}
and the components with $\theta$ replaced by $\varphi$ in Eqs.~(\ref{Rtth}) and~(\ref{Rzth}) are equal to those with $\theta$. The first two describe the tidal forces on an observer at rest and vanish for $\phi=0$. The last two are the curvature of the spatial section. Each component appears four times in the sum $R_{abcd}R^{abcd}$, and therefore
\begin{equation}
\mathcal K=4R_{\hat t\hat z\hat t\hat z}^2+8R_{\hat t\hat \theta\hat t\hat \theta}^2+8R_{\hat z\hat \theta\hat z\hat \theta}^2+4R_{\hat \theta\hat \varphi\hat \theta\hat \varphi}^2 . \label{Kgen}
\end{equation}
For $\phi=0$ it reduces to
\begin{equation}
\mathcal K=\frac{8\ddot r^{\,2}}{r^2P^4}+\frac{4}{r^4P^2}. \label{K0}
\end{equation}

Since $\mathcal K$ is a sum of squares, it is finite at a point if and only if the four components are finite there. The Ricci tensor is a linear combination of them, so $R$ and $R_{\mu\nu}R^{\mu\nu}$ are also finite. If $r(z)>0$ and the redshift function is regular, the only function that can diverge at finite $z$ is $\ddot r$. The curvature is therefore finite in the whole wormhole, and not only at the throat, if $\ddot r$ is finite everywhere.

At a throat, where $\dot r=0$, $P=1$ and $\ddot r=-z''/z'^3$,  Eq.~(\ref{Kgen}) reduces, when $\phi$ is a regular function of $r$, to
\begin{equation}
\mathcal K(r_0)=\left(\frac{z''(r_0)}{z'^3(r_0)}\right)^2\left[\frac{8}{r_0^2}+4\phi'^2(r_0)\right]+\frac{4}{r_0^4}. \label{eq:Kthroat}
\end{equation} The Kretschmann scalar is finite there for nondegenerate and degenerate throats and diverges for singular ones, in agreement with Table~\ref{tab:throats}. For asymptotically flat wormholes it tends to zero on the two sides.


\begin{thebibliography}{99}
\bibitem{Morris 1} M. S. Morris and K. S. Thorne, Wormholes in spacetime and their use for interstellar travel: A tool for teaching general relativity, Am. J. Phys. {\bf 56}, 395
(1988).

\bibitem{Morris 2} M. S. Morris, K. S. Thorne and U. Yurtsever, Wormholes, Time Machines, and the Weak Energy Condition, Phys. Rev. Lett. {\bf 61}, 1446 (1988).

\bibitem{Visser} M. Visser, Lorentzian Wormholes: From Einstein to
Hawking, (American Institute of Physics, New York, 1995).

\bibitem{Bahamonde2016} S. Bahamonde, M. Jamil, P. Pavlovic and M. Sossich,
Cosmological wormholes in $f(R)$ theories of gravity, Phys. Rev. D \textbf{94}, 044041 (2016).

\bibitem{LoboOliveira2009} F. S. N. Lobo and M. A. Oliveira, Wormhole geometries in $f(R)$ modified theories of gravity, Phys. Rev. D \textbf{80}, 104012 (2009).
%

\bibitem{Rahaman} F. Rahaman, S. Sarkar, Ksh. N. Singh and N. Pant, Generating functions of wormholes, Mod. Phys. Lett. A \textbf{34}, 1950010 (2019).

\bibitem{Mishra} A.K. Mishra, U.K. Sharma, A new shape function for wormholes in f(R) gravity and General Relativity, New Astron. {\bf 88}, 101628 (2021).

\bibitem{Ghosh} B. Ghosh, S. Dutta, S. Mukerji and S. Chakraborty, Static spherically symmetric wormhole with quadratic shape function and particle trajectories around it, Int. Jour. Mod. Phys. A {\bf 36}, 2150046 (2021).

\bibitem{Samanta} G C. Samanta, N. Godani, and K. Bamba, Traversable wormholes with exponential shape function in modified gravity and general relativity: A comparative study, Int. J. Mod. Phys. D \textbf{29}, 2050068 (2020).

\bibitem{Cataldo:2017ard} M.~Cataldo, L.~Liempi and P.~Rodr{\'\i}guez, ``Traversable Schwarzschild-like wormholes,'' Eur. Phys. J. C \textbf{77}, no.11, 748 (2017).

\bibitem{Cataldo:2017yec} M.~Cataldo and F.~Orellana, ``Static phantom wormholes of finite size,'' Phys. Rev. D \textbf{96}, no.6, 064022 (2017).

\bibitem{Kuhfittig} P. K. F. Kuhfittig, Gravitational lensing of wormholes in the galactic halo region, Eur. Phys. J. C \textbf{74}, 2818 (2014).

\bibitem{Garattini} R. Garattini and P. Channuie, Traversable wormholes supported by holographic dark energy with a modified equation of state, Nucl. Phys. B {\bf 1005}, 116589 (2024).

\bibitem{Tello} F. Tello-Ortiz, S.K. Maurya and P. Bargueño, Minimally deformed wormholes,
Eur. Phys. J. C {\bf 81}, 426 (2021); {\bf 82}, 742(E) (2022).

\bibitem{Jusufi} A. Övgün, K. Jusufi and İ. Sakallı, Exact traversable wormhole solution in bumblebee gravity, Phys.Rev.D {\bf 99}, 024042 (2019).

\bibitem{Charalampidis2013} E. Charalampidis, T. Ioannidou, B. Kleihaus and J. Kunz, Wormholes threaded by chiral fields, Phys. Rev. D \textbf{87}, 084069 (2013).

\bibitem{Crispim2025} T. M. Crispim, M. V. de S. Silva, G. Alencar, C. R. Muniz and D. S\'aez-Chill\'on G\'omez, Field sources for wormholes with multiple throats/anti-throats, Class. Quantum Grav. \textbf{42}, 085005 (2025).

\bibitem{Antoniou2020} G. Antoniou, A. Bakopoulos, P. Kanti, B. Kleihaus and J. Kunz, Novel Einstein-scalar-Gauss-Bonnet wormholes without exotic matter, Phys. Rev. D \textbf{101}, 024033 (2020).

\bibitem{Rueda} A. Rueda, R. Avalos and E. Contreras, Construction of a traversable wormhole from a suitable embedding function, Eur. Phys. J. C, {\bf 82}, 605 (2022), arXiv:2208.09048 [gr-qc].

\bibitem{Rueda A} A. Rueda and E. Contreras, Geodesic analysis and steady accretion on a traversable wormhole, Annals Phys. {\bf 459}, 169540 (2023).

\bibitem{TwoThroats} M. Cataldo, A. Cid and P. Labra\~na, Two-throat asymptotically flat wormholes, Eur. Phys. J. C \textbf{86}, 402 (2026).

\bibitem{LoboN} F. S. N. Lobo, M. E. Rodrigues and G. I. R\'ois, Exact ultrastatic multi-throat wormholes: Geometry, energy conditions, and optical cavities, arXiv:2611.24965 [gr-qc] (2026).

\bibitem{Pradhan2026} A. Pradhan, K. Ghaderi, M. Zeyauddin and K. Karimizadeh, Finite mass two throat wormholes: global light rings, branch resolved strong lensing, and scalar transmission, Eur. Phys. J. C \textbf{86}, 1276 (2026).

\bibitem{Amaral2026} Y. Amaral, M. S. Cunha, C. R. Muniz and M. O. Tahim, Traversable double-throat wormholes in a string cloud background, arXiv:2604.06526 [gr-qc] (2026).

\bibitem{Cunha2026} M. S. Cunha, C. R. Muniz, V. H. U. Borralho and G. Alencar, Multi-throat generalized Ellis--Bronnikov wormholes with asymptotic string-cloud behavior, arXiv:2611.19808 [gr-qc] (2026).

\bibitem{HochbergVisser} D. Hochberg and M. Visser, Geometric structure of the generic static traversable wormhole throat, Phys. Rev. D \textbf{56}, 4745 (1997).

\bibitem{KarEB} S. Kar, S. Minwalla, D. Mishra and D. Sahdev, Resonances in the transmission of massless scalar waves in a class of wormholes, Phys. Rev. D \textbf{51}, 1632 (1995).

\bibitem{Lobo2005} F. S. N. Lobo, Phantom energy traversable wormholes, Phys. Rev. D \textbf{71}, 084011 (2005).

\bibitem{LoboStab} F. S. N. Lobo, Stability of phantom wormholes, Phys. Rev. D \textbf{71}, 124022 (2005).

\bibitem{Visser2003} M. Visser, S. Kar, and N. Dadhich,
Traversable wormholes with arbitrarily small energy condition violations,
Phys. Rev. Lett. \textbf{90}, 201102 (2003).
%

\bibitem{Sanchez2004} M.~S\'anchez, On the geometry of static spacetimes, Nonlinear Anal. \textbf{63}, e455 (2005).
%

\bibitem{Israel1966} W. Israel,
Singular hypersurfaces and thin shells in general relativity,
Nuovo Cimento B \textbf{44}, 1 (1966); \textbf{48}, 463(E) (1966).
%

\bibitem{Dadhich2002} N. Dadhich, S. Kar, S. Mukherji and M. Visser, $R=0$ spacetimes and self-dual Lorentzian wormholes, Phys. Rev. D \textbf{65}, 064004 (2002).

\bibitem{Godani} N. Godani, G.C. Samanta, Traversable Wormholes and Energy Conditions with Two Different Shape Functions in f(R) Gravity, Int. J. Mod. Phys. D {\bf 28}, 1950039 (2019).

\bibitem{Sadeghi} J. Sadeghi, M. Shokri, S. N. Gashti, B. Pourhassan and P. Rudra, Traversable wormhole in logarithmic f(R) gravity by various shape and redshift functions, Int. J. Mod. Phys. D {\bf 31}, 2250019 (2022).

\bibitem{Archana} A. Dixit, C. Chawla and A. Pradhan, Traversable wormholes with logarithmic shape function in f(R,T) gravity, Int. J. of Geom. Methods Mod. Phys., {\bf 18}, 2150064, (2021).

\end{thebibliography}
\end{document}